\documentclass[pre,showpacs,reprint,doublecolumn]{revtex4-1}
\usepackage{amsmath,amssymb,latexsym}
\usepackage{rotating}
\usepackage{color}
\usepackage[utf8]{inputenc}
\usepackage{graphicx} 
\graphicspath{{./figures}}
\usepackage{epstopdf}
\usepackage{xcolor}
\usepackage{ulem}

\usepackage[colorlinks = true,
            linkcolor = blue,
            urlcolor  = blue,
            citecolor = blue,
            anchorcolor = blue]{hyperref}

\begin{document}

\title{Leveraging time-independent density functional theory for spectroscopic calculations.
 Application to highly compressed hot titanium plasmas at Mott transitions.}

\author{M. W. C. Dharma-wardana}
\email{chandre.dharma@yahoo.ca}
\affiliation{D\'{e}partement de physique, Universit\'{e} de Montr\'{e}al, 
C.P. 6128. Succ.-Centre-ville, Montr\'{e}al, Qu\'{e}bec, H3C 3J7 Canada}

\begin{abstract}
 Density functional theory (DFT) solves the many-particle problem efficiently to provide accurate total energies and densities while sacrificing excitation spectra. We seek to leverage  DFT calculations for
 plasma spectroscopy without invoking time-dependent formulations which are difficult to 
implement for highly-compressed hot ultrafast matter. A self-interaction-corrected transition-state formulation inclusive of 
electron-hole relaxation is implemented for leveraging \textit{thermodynamic} 
average-atom models such as the neutral-pseudo-atom (NPA) model for \textit{spectroscopy}. Both numerical 
Kohn--Sham orbitals and an NPA-fitted hydrogenic 
semi-analytic benchmark are studied, achieving $0.01\%$--$0.03\%$ agreement 
across H-like, He-like, and Li-like 10 to 13$\times$ compressed Ti plasmas 
for electron temperatures $T_e$ in the keV range (10 to 30 million Kelvin) and ion
 temperatures $T_i \sim 20$~eV.
 Line broadening is evaluated via  multi-ion quantum partial-wave $T$-matrix scattering  via the NPA-generated ion-ion structure factor, revealing a $20$\% to $33$\%
line-width narrowing from attenuated small-angle forward scattering. 
The interactions of emitter and perturber 
core levels are treated via multi-center Slater--Koster
 $\sigma$--$\pi$ tight-binding inside the first coordination shell.
 Spectroscopic signatures of the incipient 
\textit{Mott transition}---bonding-antibonding sub-band splitting, broadening by diagonal (Anderson) and off-diagonal (Lifshitz) disorder
 and enhanced phase-shift broadening---are 
illustrated for titanium plasmas in the ultra-fast
 dense-matter regime ($T_e \gg T_i$).
\end{abstract}

\maketitle

\section{Introduction}
\label{sec:intro}
Dense, strongly coupled plasmas ($\Gamma_{ii} \gg 1$) are generated in
high-energy-density experiments relevant to a variety of disciplines such
 as laser-matter interactions, nuclear-fusion
 studies, astrophysics and novel materials science
 ~\cite{GaffneyHDP18,Grabowski20, Hull20}. X-ray emission lines 
serve as primary diagnostics of electron temperature $T_e$, 
mass density $\rho$, and ionization balance of such matter which may 
exist  only transiently in the \textit{ultrafast-matter regime} of two-temperature
quasiequilibria where $T_e > T_i$, where $T_i$ denotes the 
ion temperature~\cite{yaakobi1977,Milsch88, ELR98}. 

The main objective of the present study is the adaptation of finite-$T$
 thermodynamic DFT which uses fractional occupations to construct a DFT
for spectroscopy (DFTS) where integer occupations with short-lifetimes
apply. We avoid time-dependent methods~\cite{Grimaldi85} and emphasize numerical
 simplicity coupled with rigorous adherence to the concepts of DFT.

The formal theory of spectral line shapes began with the work of 
Anderson~\cite{Anderson49} in 1947, Martin and 
Schwinger~\cite{MartinSchw57} in 1957
who proposed diagrammatic methods for evaluating the current-current
 correlation function of the entire system. Ugo Fano~\cite{Fano1963} in 1963
 restructured the problem using Liouville space and projection
 operator techniques and introduced a ``width and shift operator''
acting on the emitter eigenstates.
In two influential papers, Hussey, Dufty and Hooper (HDH) in 1975  applied 
 many-body kinetic theory and time correlation functions to Fano's abstract
 formulation of line broadening~\cite{HDH75,HDH77}.
 Stark broadening using microfields, impact
approximations etc., were formally brought together by HDH
 and implemented in numerical codes.  A general theory of line
 broadening using the Martin-Schwinger technique  and Zubarev's thermal
 Green's functions~\cite{Kraeft86} was presented
by Dharma-wardana~\cite{CDWPhysica78} in 1978, 
via the plasma dielectric function. However, these methods, as well 
as those of HDH, were limited to 
second-order perturbation theory in the relevant interactions. 
Numerical evaluations of the corresponding diagrams at finite 
temperature~\cite{RichAsh94} demanded a \textit{tour de force}.

The advent of density functional theory~\cite{KohnSham65, Mermin65}
 led to a successful reduction of the
many-body problem to a computationally tractable one-body problem for
the calculation of the total  free energy $F(T_e, n_e,\rho)$
of the system. The two-body $e$-$e$ interaction
 is replaced by a finite-$T$ one-body exchange-correlation (xc)
functional for electrons~\cite{PDW84, PDW2000, Karasiev17, GDS17}. 
The ion-ion many-body problem can also be reduced to a one-body
problem using a highly non-local ion-ion xc-functional obtained
explicitly as a functional of the pair-distribution function (PDF)
$g_{ii}(r)$ of the ions~\cite{DWP82}. 

DFT-based Average-Atom (AA)  models,
 such as the finite-temperature Neutral Pseudo-Atom (NPA) model
 \cite{DWP82, Pe-Be90, eos95} are non-perturbative
 and fully capture self-consistent plasma screening, continuum lowering,
 and also many-center ionic correlations via the ion-ion correlation
 functional constructed from  the PDF $g_{ii}(r)$. 
However, in standard calculations, the internal electronic states of
 the field ions are frozen in pseudopotentials. 
 
 Even with `all-electron
 calculations', the Kohn-Sham eigenfunctions and eigenvalues
of the neutral-pseudo atom (or from many-ion codes
such as VASP~\cite{VASP})  provide only the
physical one-body density and the total free energy but \textit{does not}
provide the physically valid energy eigenstates.  Static DFT is not
 geared for spectroscopic calculations as it uses fractional
electron occupations needed for capturing the total free energy
 and evaluating thermodynamics correctly.
 Raw differences between such thermally occupied
 Kohn--Sham eigenvalues omit intra-atomic self-interactions and
 electron--hole vertex cross-terms, while the use of pseudopotentials
(with frozen cores) overlook multi-center orbital
 hybridization when outer bound states
 approach pressure ionization (Mott transition). The
bound electronic states of the emitter can directly interact with the
bound states of the perturber when energy-level 
delocalization occurs near pressure or temperature transitions.

Here we present an integrated  framework for
 leveraging the NPA bound and continuum states and eigenvalues
 to deal with optical transitions, taking account of
 strong correlations in equilibrium warm-dense matter
or in dense ultra-fast matter.
We take account of possible
 pressure and temperature transitions at Mott thresholds. The
 methods presented here eliminates the well-known problem
 of spurious discontinuities in thermodynamic
 properties~\cite{majumdar65}
  that may appear in some AA moddels at Mott transitions.
 Section \ref{sec:npa_pol} summarizes the NPA 
 one-electron theory and relates it to continuum lowering and
one-body quasi-particle properties~\cite{PDW-Dyson84, hop1992}.
Readers more interested in bound-bound optical transitions may go  
directly to  Section~\ref{sec:slater_sic} where we derive
 the two-body emission spectra using a self-interaction-corrected (SIC) 
Slater transition-state approach.  We use numerical NPA wavefunctions
 and  also NPA-calibrated hydrogenic orbitals to provide a semi-analytic
benchmark (see Sec.~\ref{sec:slater_sic}). There we show how
 the NPA thermodynamic occupations of bound energy levels
 can be leveraged into calculations of the weight of, say, H-like, He-like,
 and Li-like line-emission components in a given plasma specified by its density
 $\rho$, temperatures $T_e, T_i$ and the NPA-generated thermodynamic
average ionization state $Z^*$. 
 
Section~\ref{sec:qm_broadening} develops the
 cutoff-free quantum partial-wave $T$-matrix electron-impact
 linewidth formalism and contrasts it with the semiclassical
 Bethe--Baranger approximation. Section~\ref{sec:tb_mott}
incorporates the $\sigma$--$\pi$ tight-binding hybridization
of the bound-electron states of the emitter with the electronic
 states of the perturbers in the cage of nearest
 neighbours ($nn$) defined by the first
 peak of $g_{ii}(r)$, calculated via the NPA. Diagonal (Anderson)
 and off-diagonal (Lifshitz) disorder are treated and the
 resulting spectroscopic signatures of the Mott transition
 worked out, with explicit numerical examples. 
 
 Finally, Section~\ref{sec:results} presents
complete numerical results for compressed H-like, 
He-like, and Li-like titanium plasmas where we display
typical line-broadened spectra inclusive of multi-ion
electron-impact effects calculated via a $T$-matrix approach. 

\subsection{Specific plasmas chosen for study}
\label{subsec:3-plasmas}
The theory will be illustrated by numerical applications to three
representative plasmas that are not meant to analyze any
actual experimental spectroscopic data, although they are
 motivated by recent plasma micropinch experiments~\cite{Kraus26}:
\begin{enumerate}
    \item H-like Ti plasma: $\rho = 63.0~\mathrm{g/cm^3}$, $r_{\mathrm{ws}} = 
    1.267~a_0$, $r_s = 0.4592~a_0$, $T_e = 2.50~\mathrm{keV}$, $Z^* = 21.00$;

    \item He-like Ti plasma: $\rho = 51.8~\mathrm{g/cm^3}$, $r_{\mathrm{ws}} = 
    1.356~a_0$,  $r_s = 0.4995~a_0$, $T_e = 1.65~\mathrm{keV}$, $Z^* = 20.01$;

    \item Li-like Ti plasma at the threshold of a Mott transition: $\rho = 
    62.4~\mathrm{g/cm^3}$, $r_{\mathrm{ws}} = 1.271~a_0$, $r_s = 0.4754~a_0$,
    $T_e = 1.20~\mathrm{keV}$, 
    $Z^* = 19.11$.
\end{enumerate}
These three conditions are designated as H-like, He-like, or Li-like, based 
solely on their thermodynamically averaged effective ionic charge $Z^*$ as seen
by a static probe well outside the atom. However, when dealing with bound-bound
transitions, the electron-hole pair $A^+_2A_1$ where an electron is removed from
bound level ``1'', (say, 3$p$) and moved to the level ``2'' (say, 1$s$) probes the
ion from \textit{inside} the atomic core; the Li-like ion may well be more like
 a He-like ion or an H-like ion for some bound-bound transitions. In other words,
 the spectrum of Li-like Ti is expected to contain Li-like, He-like
and H-like contributions. This is also evident from the ``raw'' level structure of, say,
the Li-like NPA atom (with DFT $Z^*=19.11$) given in Table~\ref{tab:Li-levels} which
supports several transitions. Details of the energy-levels for the He-like and H-like
 Ti-plasmas are given in the Appendix.

\begin{table}[t]
\caption{The ``raw'' NPA energy levels (in $\mathrm{Ry}$) and details
 of the bound eigenstates of Li-like Ti ions in a plasma 
with $Z^* = 19.11, T_e = 1.2$ keV, $\mu_e =-246.50$ Ry, and $\rho$ = 
62.4 g/cc, i.e., $r_{\rm ws} = 1.271~a_0$) and $n_e=0.15\times 10^25$ e/cc.}
\label{tab:Li-levels}
\begin{ruledtabular}
\begin{tabular}{lcccc}
States           & Energy                    & Occup.   & radius   & Charge in\\
 $\;\;\;\;(n,l)$         & -$\varepsilon_{nl}$ &  $f_{nl}$        &  $\langle r_{nl}\rangle$ a.u. &  WS-sphere \\
\hline
$1s$ $(1,0)$ & 407.40 & 0.8610 & 0.0678 & 1.000  \\
$2s$ $(2,0)$ & 54.012 & 0.1013 & 0.2892 & 1.000  \\
$2p$ $(2,1)$ & 50.140 & 0.0974 & 0.2472 & 1.000  \\
$3s$ $(3,0)$ & 1.6721 & 0.0586 & 0.8706 & 0.861  \\
$3p$ $(3,1)$ & 0.1752 & 0.0577 & 0.9866& 0.795 \\
\hline
\end{tabular}
\end{ruledtabular}
\end{table}

It is seen that while the 1$s$ level is 86\% He-like, the third electron
(which makes the ion look like a Li ion for $r\gg r_{\rm ws}$) is distributed
among the other levels in this thermodynamic DFT calculation.
 A transient internal density fluctuation $A^+_2A_1$ associated with an
optical emission
would see an effective He-like ionic charge. In fact, in this
study we demonstrate that the line-spectrum of the ``Li-like'' plasma
is dominated by He-like, Li-like and H-like
features in that order of intensity when the analysis is adapted for
spectroscopy. That is, the thermodynamic (DFT) Li-like ion,
 when mapped to its line-emission 
basis appropriate for DFTS, actually yields a distribution containing 
$\sim 10\%$ H-like, $32\%$ He-like, and $28\%$ Li-like spectroscopic emitters.
Similarly, the thermodynamic (DFT) He-like plasma is reconstructed to contain $\sim 33\%$ 
H-like, $17\%$ He-like, and $7\%$ Li-like features, 
while the thermodynamic H-like ion
resolves into $\sim 23\%$ H-like, $3\%$ He-like, and $0.1\%$ Li-like 
components in DFTS. 

Furthermore, we construct an effective hydrogenic model where
respective shell-specific $Z_{nl}$ values (see Eq.~\ref{eq:zeff_hyd}) will be used.
 These are merely derived quantities from the DFT-NPA and do not displace
 the over-all $Z^*$ obtained from the Friedel sum of phase shifts.
 We retain these nominal classifications derived from the raw 
NPA-DFT results to refer to a given plasma (as being He-like etc.)
as they establish the basic thermodynamic coordinates for 
our DFTS (spectroscopic) analysis which is available \textit{post facto}. 

Table~\ref{tab:Li-levels} shows that the Ti ion in the Li-like
 plasma does not have a 3$d$ level,
 and that $\sim 20$\% of the 3$p$ level charge density is \textit{outside} the ion's
Wigner-Seitz sphere.  The overlap of the bound-electron
 density of the emitter with its cage of nearest-neighbours---defined by $g_{ii}(r)$---
  is shown in Fig.~\ref{fig:Li-likegrsk}. As seen in the figure, the enhanced
occupation (a full electron in 3$p$, rather than a fractional occupation) of the 
upper level prior to the optical transition increases the interaction between the
emitter orbital and the inner levels of the $nn$-perturbers.
  These tight-binding (TB) interactions delocalize the orbital
 just prior to the Mott transition of
 the level when it becomes a full continuum state.
This leads to a new, dominant mechanism for the width and shift of, for example,
$3p \to 1s$ transitions in this type of plasma.

\section{Breakdown of Microfield models and Doppler
 Broadening in Strongly Coupled Plasmas}
\label{sec:cage_physics}
In weakly coupled, dilute plasmas ($\Gamma_{ii} \ll 1$), spectral line
broadening is conventionally treated by convolving thermal Doppler
 broadening with quasi-static ionic Stark broadening derived from
 independent-particle microfield distributions (such as the Holtsmark,
Hooper, or APEX models~\cite{Iglesias1983,Boercker1987}).
The standard theories of line broadening using microfields
 use sophisticated resummation techniques for ion-ion effects, but use
 simple assumptions (regarding the electric field, ion-electron and ion-ion
potentials, etc.) which are valid only in the weak-coupling
classical limit for point ions \textit{without internal structure}.

Strong coupling effects of {\it e}-{\it i} and {\it i}-{\it i} interactions are
important for line-broadening and line shifts but they
tend to be ignored in commonly used formulations~\cite{DWPmicro86}.
 Furthermore, the line-broadening theories are not usually integrated
 self-consistently with atomic physics, but utilize any
 available inputs of energy-level calculations such as ``raw'' Kohn-Sham
 eigenvalues which are not appropriate for spectroscopy.
Use of energy levels for atoms and ions in a vacuum are too far
removed for use in dense plasmas.  A detailed critique 
 of the short-comings and how they 
 may be overcome was given in Ref.~\cite{DWPmicro86}.

The DFT-NPA method deals squarely and completely with strong coupling
 effects of {\it e}-{\it i} interactions via the Kohn-Sham equation, and
the effects of {\it i}-{\it i} as well as those of
{\it e}-{\it e} interactions via xc-functionals. DFT is designed for
 calculating total energies and thermodynamics, but provides
 no conveniently implementable formulation for optical transitions
which are usually relegated to time-dependent methods.
 This shortcoming is addressed and rectified in this study aimed at
formulating a DFTS for dense plasmas based on static DFT.

\begin{figure}[t]
\centering
\includegraphics[width=0.99\linewidth]{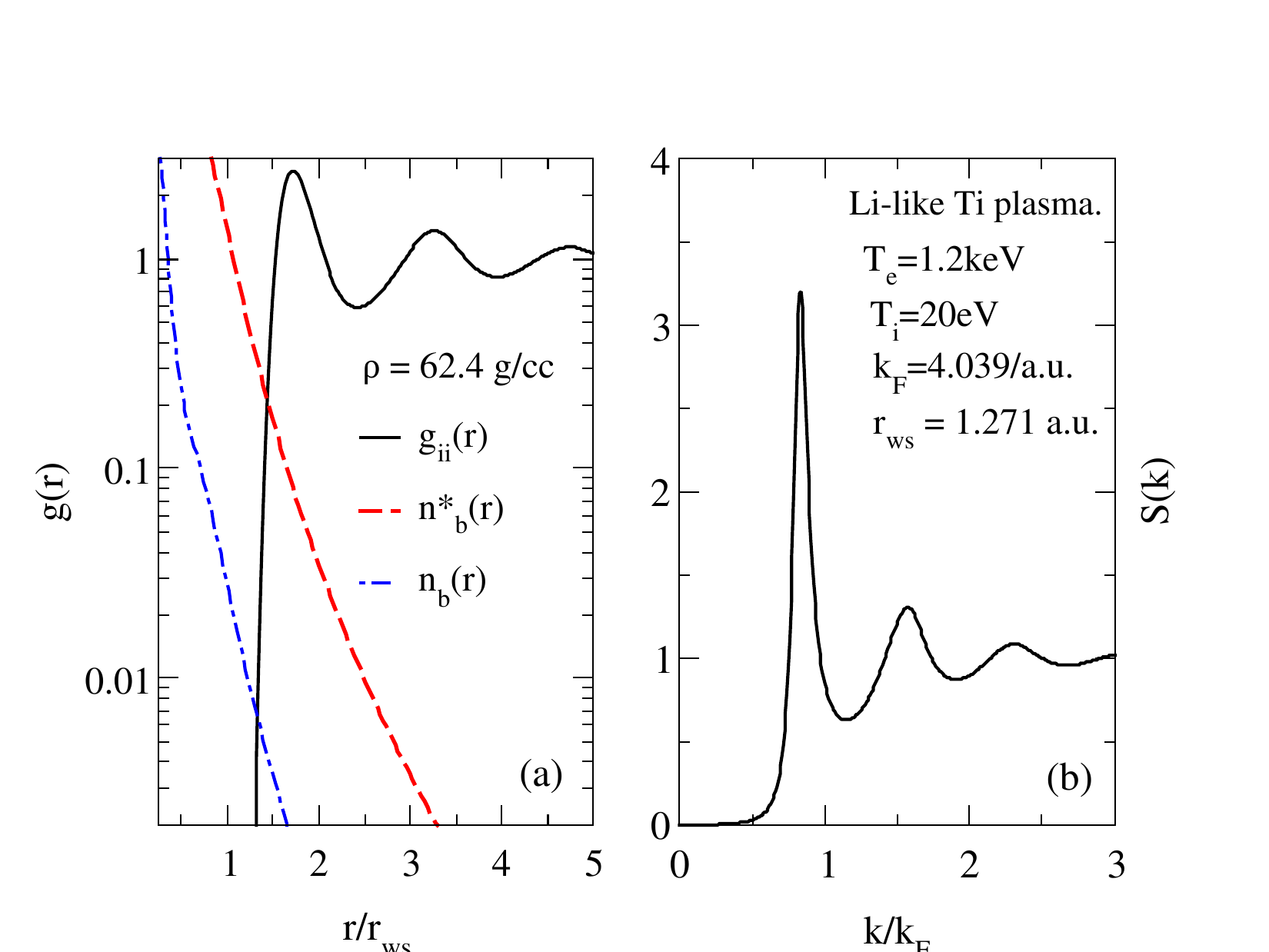}
\caption{(Color online) (a) Radial ion-ion distribution function $g_{ii}(r)$
 of hot compressed Li-like titanium plasma ($\rho = 62.5\text{ g/cc}$,
$T_e = 1.2\text{ keV}$, $T_{\text{ion}} = 20\text{ eV}$). The curve
$n_b(r)$ is the bound-electron density (e/a.u.) with 0.0577 Fermi
 occupation in the 3$p$ orbital, while $n^*_b(r)$
is when a full electron momentarily occupies it, with the density tail
reaching the cage of nearest neighbours defined by the first peak of $g_{ii}(r)$.
 The x-axis is in units of the
 Wigner-Seitz radius $r_{\rm ws}$. Panel (b) shows the strongly 
correlated ion-ion structure factor $S_{ii}(k)$ which vitiates 
single-ion models of electron impact broadening.
 }
\label{fig:Li-likegrsk}
\end{figure}

\begin{figure}[htbp]
 \centering  
  \begin{minipage}{0.48\textwidth}   !------------------------
 \centering
 \includegraphics[width=\linewidth]{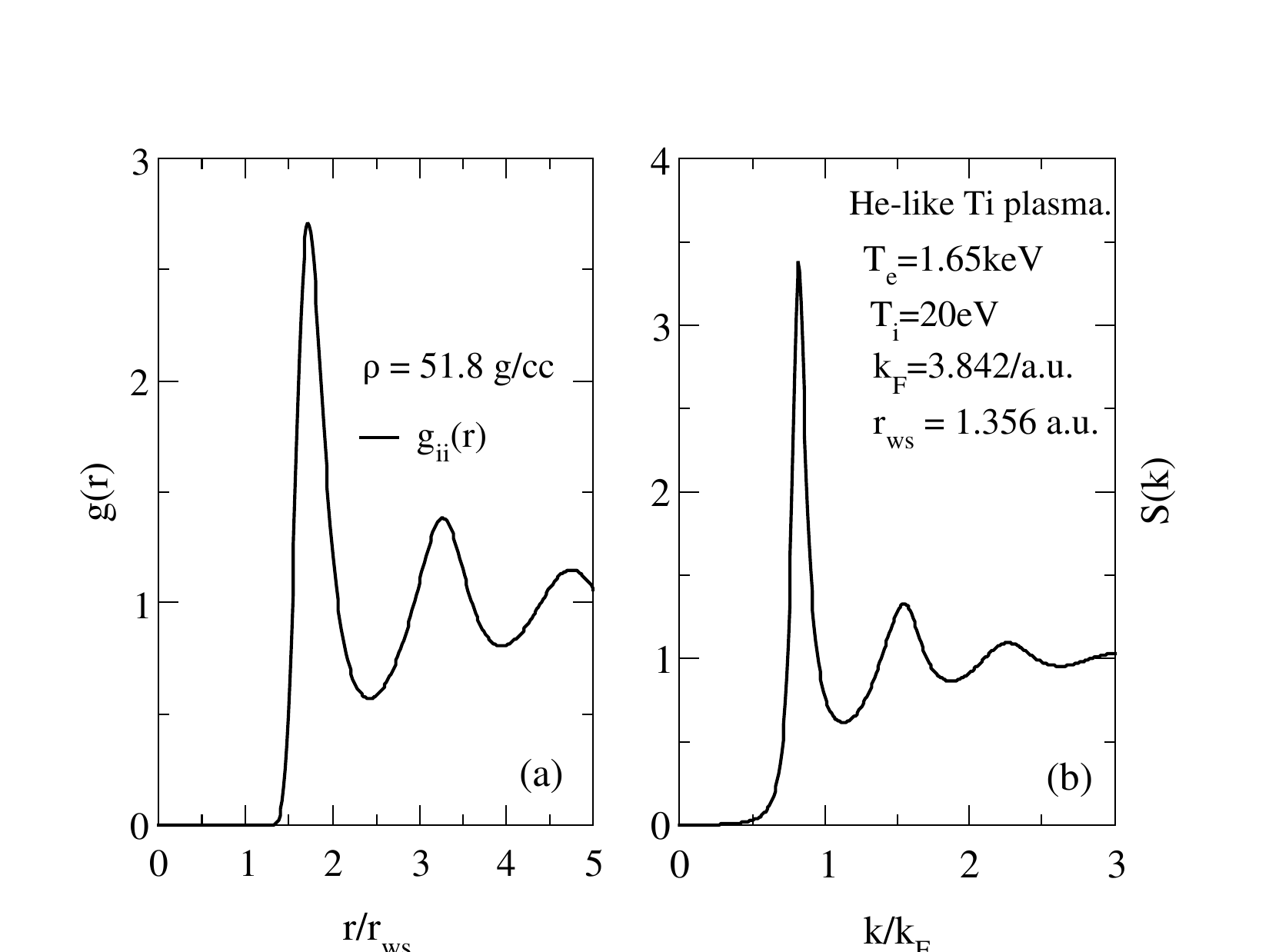}
\caption{(color online) $g_{ii}(r)$ and $S_{ii}(k)$ for He-like Ti-plasma} 
\label{fig:He-likegrsk}
\end{minipage} !--------------
\hfill 
 \begin{minipage}{0.48\textwidth}  !-------
\centering
\includegraphics[width=\linewidth]{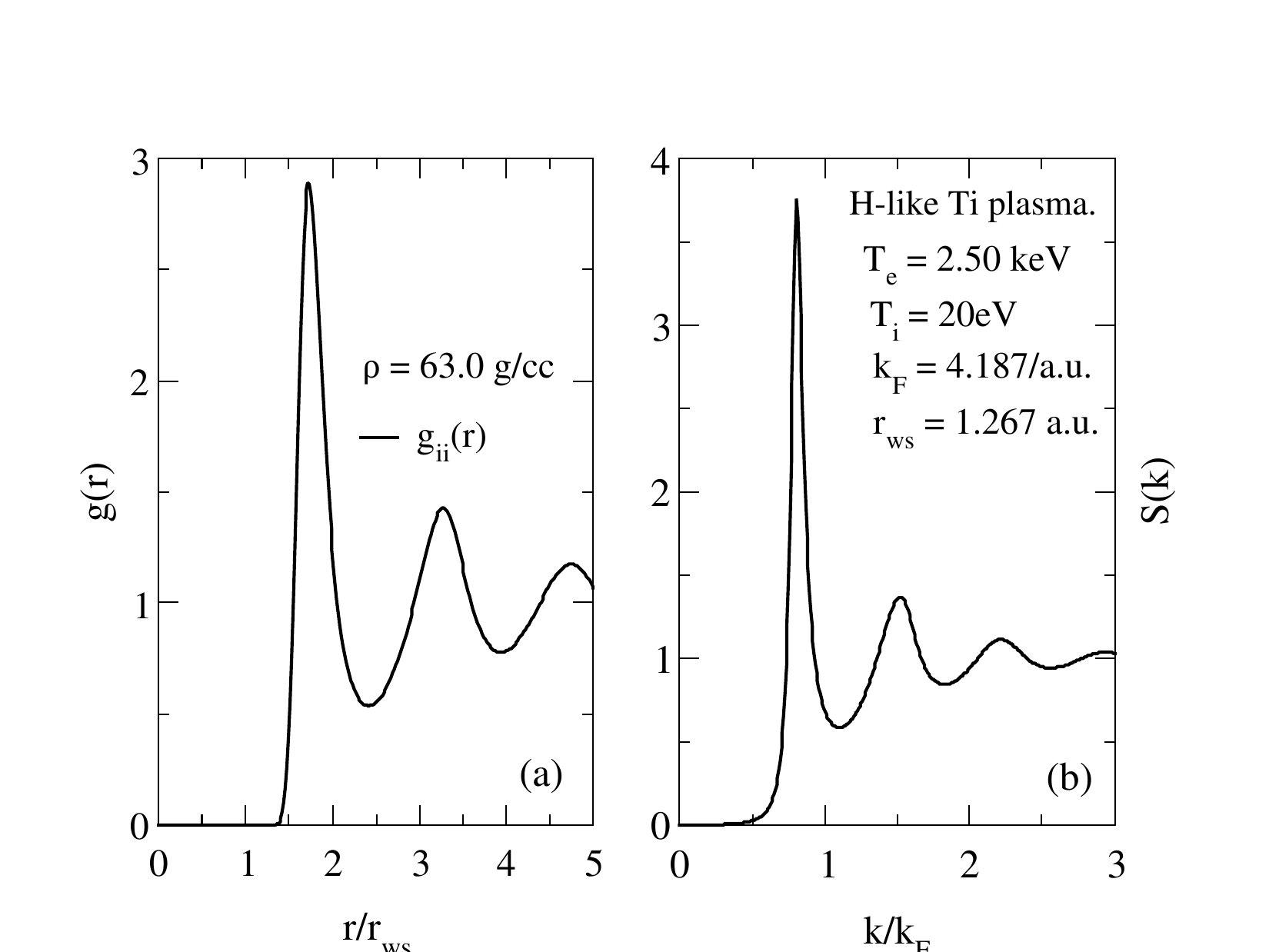}
\caption{As in Fig.~\ref{fig:He-likegrsk}  for H-like Ti-plasma}
\label{fig:H-likegrsk}
\end{minipage}           !------------
\end{figure}

Figs.~\ref{fig:He-likegrsk} and \ref{fig:H-likegrsk} display the $g(r), S(k)$ for
He-like and H-like Ti-plasmas studied here.
When the plasma enters  the strongly coupled dense-fluid
 regime ($\Gamma_{ii} \gg 1$), the
emergence of short-range ionic order manifests as a pronounced first
coordination peak in the ion-ion pair-distribution function $g_{ii}(r)$
(see Figs.~\ref{fig:Li-likegrsk},\ref{fig:He-likegrsk},\ref{fig:H-likegrsk})
at $r_{\mathrm{nn}} \approx 1.6-1.7\,r_{\mathrm{ws}}$.
This  invalidates the
 standard line broadening models which use the classical
trajectory of \textit{a single} point-like perturber. The ion-ion structure factors $S_{ii}(k)$
 with a first-peak of about 3-4, and with small-$k$ scattering highly suppressed,
show that electron impact involves a highly correlated \textit{ion distribution}
rather than a  single ion. We summarize the consequent strong-coupling effects
below:

\begin{enumerate}
\item \textbf{Quenching of Static Dipolar Microfields:} Because the
time-averaged coordination shell defined by the first peak of $g_{ii}(r)$
is spherically symmetric 
for a uniform fluid, the average
electric microfield at the emitter nucleus vanishes identically
($\langle \mathbf{E} \rangle = 0$). Conventional microfield models treat
ionic perturbers as independent structureless point charges,
 and use $g_{ii}(r)$ merely to constrain the
second moment $\langle E^2 \rangle$ of the field distribution,
(as in the APEX model) 
emphasizing linear Stark broadening. In reality, only dynamic,
time-dependent multipolar ($p$-wave, $d$-wave, and higher-order)
asymmetric distortions of the surrounding coordination cage generate a
non-zero instantaneous microfield, severely suppressing conventional
dipolar Stark broadening.

\item \textbf{Suppression of Doppler Broadening:} In a
strongly coupled fluid, ions are no longer free-streaming
particles. That is, the wavefunction of the center of mass of
 a perturber cannot be represented as a planewave with
momentum $k_{\rm cm}$.
Instead, each emitter is trapped within the potential well of
its surrounding coordination cage, transforming translational motion into
collective longitudinal (ion-acoustic) and transverse/local (ion-optical or
Einstein-like) phonon modes characterized by the frequency $\Omega_E$.
Because the root-mean-square vibrational displacement $u_{\rm rms}$
remains much smaller than the reduced X-ray wavelength
 ($k u_{\rm rms} \ll 1$), free-streaming Gaussian
Doppler broadening is suppressed via Dicke
 narrowing~\cite{DickeNarrowing},
leaving most of the spectral weight in a sharp zero-phonon core.

\item \textbf{Electron delocalization into the nearest-neighbour
 perturbers:}
With quasistatic ion microfields quenched by cage symmetry
 and thermal Doppler motion suppressed by collective caging,
 the spectral line shape in strongly coupled plasmas is governed
 instead by short-ranged quantum electron--ion impact scattering
 (Section~\ref{sec:qm_broadening}). When compression drives
 outer bound orbitals into overlap with the nearest-neighbour
perturbers, i.e., the first-shell of neighbors defined by the
first peak of $g_{ii}(r)$, line shifts and widths are
subject to multi-center tight-binding
hybridization and structural cage disorder (Section~\ref{sec:tb_mott}).

\item \textbf{Need for coherent multi-ion electron-impact broadening}
The usual $T$-matrix formulations of electron scattering for calculating
impact broadening tend to use an uncorrelated single ion as the scattering
center. However, coherent multi-ion scattering effects are very important in
strongly-coupled systems with structure factors such as displayed in
Fig.~\ref{fig:Li-likegrsk}.

\end{enumerate}

\section{Mono-Electronic excitations via the NPA model}
\label{sec:npa_pol}
The `non-physical' (but thermodynamically appropriate) KS-NPA energies
 that use fractional occupations can be leveraged to obtain the
 physical one-particle Dyson-like
 excitation spectrum (essentially the poles of the one-body
 Green's function) of electron-like quasiparticles  in a plasma.
Some recent experiments have explored the possibility of determining these
one-electron excitation energies and continuum lowering effects~\cite{Ciricosta2016}.

In the finite-temperature NPA model~\cite{DWP82,Pe-Be90,eos95}, 
a central nucleus of charge $Z$ is embedded in a
 self-consistent total electron density $n(r) = n_b(r) + n_f(r)$ and
 an ionic correlation cavity governed by the pair-distribution function
 $g_{ii}(r)$. Many average-atom models such as
\textit{Inferno}~\cite{Liberman1979} or \textit{Purgatorio}~\cite{Wilson2006}
and other AA models~
\cite{Pain2023,YongHou-AA-17,Murillo2013,StaSau13, PironBlenski11,Johnson09},
all impose boundary conditions at a single
Wigner--Seitz radius $r_{\mathrm{ws}}$ to confine the atomic
 electrons within the cell, and thereby shift the electron
chemical potential away from its DFT value. Rosznyai uses different
boundary conditions at the boundary of the WS-cell and also modifies
 the chemical potential~\cite{Rosznyai08}.
 In contrast, the NPA solves
 the radial Kohn--Sham equations over an extended correlation sphere
 of radius $R_c \approx 5\text{--}10\,r_{\mathrm{ws}}$ sufficiently
large such that all pair-distribution functions reach unity as $r \to R_c$.
 Encompassing the multi-ion correlation shell and the full screening
 cloud within $R_c$ ensures that the chemical potential $\mu$ is
 the chemical potential $\mu^0$ of finite-$T$ DFT and
 permits diffuse outer states (such as $3p$ near the Mott threshold) to
 extend naturally beyond $r_{\mathrm{ws}}$ without artificial
 cell-boundary confinement. The cell-boundary confinement is
in fact tantamount to the addition of an extraneous non-local 
potential not contained in the Hamiltonian of the system.

Solving the Kohn--Sham equations on a composite exponential-to-linear
 mesh over $R_c$ yields the bound-state radial wavefunctions
 $P_{nl}(r) = r R_{nl}(r)$ (normalized to $\int_0^\infty P_{nl}^2(r)\,dr = 1$),
 single-particle eigenvalues $\varepsilon_{nl}^{\mathrm{NPA}}$, 
and grand-canonical Fermi--Dirac occupations
\begin{eqnarray}
\tilde{\epsilon}_{nl} & = & \varepsilon_{nl}-\mu^0,\; \beta_e=1/T_e,  \nonumber \\
f_{nl} & = & \left[ 1 + \exp\!\left(\beta_e\tilde{\epsilon}_{nl}\right)
 \right]^{-1}, \;
N_{nl} = 2(2l+1)\,f_{nl}.
\label{eq:fermi_occ}
\end{eqnarray}
Here we use atomic units, and the temperature is in energy units (with
$k_{\rm B}=1$). The average free-electron density $n_e$ and average ion density
 $\rho$ are connected by $n_e=Z^*\rho$ where the effective ionic charge
(degree of ionization) is obtained self-consistently and unequivocally as
 the thermally averaged sum over free-electron phase shifts given by the Friedel
 scattering operator (see Eq. A3 of ~\cite{cpp25}). The question of the
ambiguity in $Z^*$~\cite{Gwane24} determined by various prescriptions
 is also addressed in Ref.~\cite{cpp25}.  The NPA $Z^*$ is an unambiguous
 thermodynamic mean value based on DFT where the total free energy is minimized, and
a many-body version of the Saha equation is implicitly solved when $Z^*$ is self-consistently
determined. Furthermore, $Z^*$  eneters into pseudopotentials, pair-potentials, and
unequivocally determines
 its line-emission optical  analogue valid for DFTS, as discuss at the end
 of Sec.~\ref{sec:results}.

Within the NPA formalism, the asymptotic continuum
 threshold ($r \to \infty$ represented by $r \to R_c$)
is referenced to the chemical potential of the uniform
free-electron fluid, $\Delta\mu_{\mathrm{xc}}(\bar{n}_e, T_e)$, whereas each
bound level $(n,l)$ inside the correlation sphere experiences the local
electrostatic screening potential plus the bound-bound and bound-free
exchange-correlation interactions~\cite{PDW-Dyson84}. 

Because orbitals of
different principal and angular quantum numbers sample different radial
regions of the inhomogeneous density $n(r)=n_b(r)+n_f(r)$ consisting of
bound and free contributions, with $n_f(r)=\Delta n_f+n_e$, the
 effective continuum lowering $\Delta I_{nl}$ at the average electron density $n_e$
varies from level to level~\cite{hop1992}. In a self-consistent NPA calculation, 
the mean ionization $Z^*$ is coupled to
$(n_e, T_e)$ by the Friedel sum rule, which enforces \textit{overall charge
neutrality} within the large correlation sphere ($R_c \simeq 10\,r_{\mathrm{ws}}$)
rather than inside the Wigner--Seitz cell.  Thus, in an NPA calculation
 $Z^* = 19.11$ cannot be held fixed in an artificial $n_e \to 0$ limit
as used in some theories of continuum lowering. Furthermore, rather than using
the  NPA eigenvalues $\varepsilon_{nl}^{\rm NPA}$ directly, we use the monoelectronic
excitation energies which approximate to the Dyson eigenvales. We therefore write
\begin{equation}
\Delta I_{nl} = (\varepsilon_{nl}^{\mathrm{NPA}}+\delta \varepsilon_{nl}^{\rm pol}) - \varepsilon_n^{\mathrm{vac}}
\end{equation}
referenced to $\varepsilon_n^{\mathrm{vac}} =
-Z^2/n^2 $ in Table~\ref{tab:mono_pol}, where $Z$ is the nuclear charge. We leave the detailed
comparison withvarious theories of  isolated-ion ionization-potential depression (i.e., continuum
lowering), as well as what can be experimentally measured, to a separate study since the main
focus of the present study is the theory of spectral lineshapes in dense plasmas.

\begin{table}[t]
\caption{NPA linear-response mono-electronic free-electron polarization
corrections ($\delta\varepsilon_{nl}^{\mathrm{pol}} =
\delta\varepsilon_{nl}^{\mathrm{coul}} + \delta\varepsilon_{nl}^{\mathrm{xc}}$,
in $\mathrm{Ry}$)~\cite{PDW-Dyson84}) and orbital-resolved continuum lowering
$\Delta I_{nl}$ for Mott-onset Li-like Titanium, $Z^* = 19.11$
($r_{\mathrm{ws}} = 1.270~a_0$, $T_e = 1.20~\mathrm{keV}$). The bottom row
gives the differential shift between $3p$ and $1s$.}
\label{tab:mono_pol}
\begin{ruledtabular}
\begin{tabular}{lrrrr}
State $(n,l)$ & $\delta\varepsilon^{\mathrm{coul}}$
 & $\delta\varepsilon^{\mathrm{xc}}$ & $\delta\varepsilon^{\mathrm{pol}}$
 & $\Delta I^{\mathrm{num}}$ \\
\hline
$1s$ $(1,0)$ & $-9.56$ & $-0.08$ & $-9.64$ & $+40.42$ \\
$2s$ $(2,0)$ & $-8.64$ & $+0.99$ & $-7.65$ & $+41.62$ \\
$2p$ $(2,1)$ & $-8.85$ & $+0.78$ & $-8.08$ & $+41.71$ \\
$3s$ $(3,0)$ & $-4.85$ & $+2.45$ & $-2.40$ & $+42.72$ \\
$3p$ $(3,1)$ & $-4.21$ & $+2.51$ & $-1.70$ & $+44.06$ \\
\hline
$\Delta_{3p - 1s}$ & $+5.35$ & $+2.59$ & $+7.94$ & $+3.64$ \\
\end{tabular}
\end{ruledtabular}
\end{table}

The NPA code calculates the state-specific linear-response mono-electronic 
free-electron polarization correction $\delta\varepsilon_{nl}^{\mathrm{pol}} = 
\delta\varepsilon_{nl}^{\mathrm{coul}} + \delta\varepsilon_{nl}^{\mathrm{xc}}$ 
(corresponding to the static Coulomb-hole plus screened-exchange, i.e., the COHSEX 
approximation of Hedin~\cite{Hedin65} for the one-particle 
self-energy~\cite{PDW-Dyson84}). This shift is evaluated by solving for the 
continuum density perturbation $\delta n_f(r)$ induced by a test charge in 
orbital $P_{nl}(r)$. As illustrated in Table~\ref{tab:mono_pol}, individual 
$\delta\varepsilon_{nl}^{\mathrm{pol}}$ values are negative ($\sim -1.7$ to 
$-9.6~\mathrm{Ry}$), reflecting the attractive stabilization of the bound 
state by its induced free-electron polarization cloud~\cite{PDW-Dyson84}. 
Because the compact inner $1s$ shell polarizes the surrounding continuum 
more strongly than the diffuse $3p$ orbital, the differential polarization 
relaxation $\Delta E_{\mathrm{pol}} = \delta\varepsilon_{3p}^{\mathrm{pol}} - 
\delta\varepsilon_{1s}^{\mathrm{pol}}$ yields a net blue shift ($+5.08$ and 
$+7.94~\mathrm{Ry}$) in the $3p \to 1s$ transition, providing an independent 
linear-response cross-check on the continuum screening relaxation embedded 
within the self-consistent Slater transition-state formulation
 discussed in Sec.~\ref{sec:slater_sic}.
\section{Self-Interaction-Corrected Slater Transition-State Energies}
\label{sec:slater_sic}
While the previous section dealt with the one-body excitation energies, here
we turn to the two-body processes that are relevant to the current-current
correlation function and spectral line shapes. We seek to calculate them
starting from the ``raw'' finite-$T$ NPA Kohn-Sham  eigenvalues and
 eigenfunctions (which are directly set up for thermodynamics, but not
directly appropriate for optical processes).

While calculations using time-dependent DFT applied to dense plasmas
 are sometimes successful~\cite{Grimaldi85}, achieving convergence
 of the NPA equations in general is difficult~\cite{Static-Dynamic06},
 especially in regions near Mott transitions, or with imposed zero or unity
occupations in bound energy levels, as needed in optical and other
transport processes.

Furthermore, time-dependent finite-$T$ xc-functionals are not adequately known,
and for hard X-ray (e.g., $3p \to 1s$ transitions $\hbar\omega \approx 5.8~\mathrm{keV}
\gg \hbar\omega_p$ in the systems studied here), the surrounding free-electron
 sea cannot dynamically
follow the high-frequency optical field, rendering non-adiabatic dynamical
screening treated in time-dependent DFT~\cite{Grimaldi85} unimportant here. Hence,
 we follow a computationally simpler strategy based on the Slater transition-state
 technique~\cite{Slater1974}, which captures the dominant static local-field
 screening and orbital relaxation of the electron--hole pair while avoiding
 the convergence instabilities of full TDDFT.

The Slater transition-state technique~\cite{Slater1974},
has a well-established domain of validity grounded in Janak's 
theorem~\cite{Janak1978,Williams1975}. By evaluating single-particle eigenvalues 
at a fictitious midpoint configuration with half-integer occupation numbers 
($f_u = 1/2, f_\ell = 1/2$), the method analytically cancels second-order 
Taylor-expansion terms of the total energy with respect to orbital occupations, 
thereby capturing electronic screening and relaxation effects accurately up to
 third order in the occupation change \textit{with just a single calculation.}

Evaluating half-integer occupations directly within standard local density
approximations (LDA) introduces an artificial energy curvature. In 
rigorous density functional theory, the total energy $E(N)$ must display straight-line
segments with sharp slope changes at integer particle numbers, mediated by a 
rigid spatial jump in the exchange-correlation potential known as the 
derivative discontinuity~\cite{Kohn86,Perdew1982}. Standard functionals smooth
out this step-like manifestation, meaning that evaluating fractional ensemble
populations $f_u = 1/2$ and $f_\ell = 1/2$ generates a spurious 
self-interaction artifact. To restore exact integer occupations, we subtract
this curvature error by evaluating the  two-electron Slater integrals 
for the direct ($F^0$) and exchange ($G^k$) processes using the converged 
NPA radial orbitals $P_{nl}(r)$. We have, in Rydberg atomic units ($e^2 = 2$):
%
\begin{align}
\begin{split}
\mbox{let}\; \Pi_{ab}(r)=P_a(r)P_b(r),\\
F^0(a, b) = 2 \int_0^\infty P_a^2(r_1) \Big[ \, &\frac{1}{r_1} \int_0^{r_1} P_b^2(r_2)\,dr_2 \\
+ &\int_{r_1}^\infty \frac{P_b^2(r_2)}{r_2}\,dr_2 \Big] dr_1,
\end{split} \label{eq:f0} \\[1ex]
G^k(a, b) = 2 \int_0^\infty \int_0^\infty \Pi_{ab}(r_1) & \frac{r_<^k}{r_>^{k+1}} \Pi_{ab}(r_2)\,dr_1\,dr_2, \label{eq:gk} \\
\mbox{and}\; \bar{G}(a,b) =  \frac{1}{2}\sum_k
\left(\begin{smallmatrix} l_a & k & l_b \\ 0 & 0 & 0 \end{smallmatrix} 
\right)^2 & G^k(a,b)
\end{align}
where $\bar{G}(a,b)$ is the configuration-averaged exchange.
%

Beyond resolving this electron xc-functional artifact, a secondary, 
ensemble-level correction must be applied to isolate discrete spectroscopic 
channels from the plasma medium. In a standard finite-temperature average-atom
framework, the self-consistent potential is generated from macroscopically 
smeared, fractional ensemble populations $N_{nl} = g_{nl}f_{nl}$. While exact 
for the thermodynamic functions that constitute the primary objective of 
DFT, evaluating a real, isolated optical transition within this fractionally 
averaged description introduces an unphysical background. To 
capture true microscopic line profiles, we strip out these statistical 
occupations entirely by freezing every electron shell into a discrete, 
integer or zero occupation. This maps the continuous plasma ensemble onto 
distinct, physically realizable quantum states defined by an integer-based passive 
atomic core ($N_{1s}^{\mathrm{core}} \in \{0, 1, 2\}$) together with integer-based 
target spectator configurations ($N_{nl}^{\mathrm{spec}}$). 

Implementing these integer-based configurations yields the definitive 
self-interaction-corrected DFTS transition energy:
\begin{equation}
\begin{aligned}
E_{u \to \ell}^{\mathrm{SIC}} &= \Delta E_{\mathrm{raw}} \\
&+ N_{1s} \big[ F^0(1s, u) - F^0(1s, \ell) \big] \\
&+ N_{1s}^{\mathrm{core}} \big[ F^0(1s, u) - \bar{G}(1s, u) 
- F^0(1s, \ell) \big] \\
&- \sum_{n'l' \neq 1s} \big( N_{n'l'} - N_{n'l'}^{\mathrm{spec}} \big) 
\Delta E_{n'l'}^{\mathrm{spec}},
\end{aligned}
\label{eq:esic}
\end{equation}
where $\Delta E_{\mathrm{raw}} = \varepsilon_u^{\mathrm{NPA}} -
\varepsilon_\ell^{\mathrm{NPA}}$ and the energy shift contributed per 
spectator electron in subshell $n'l'$ is given by:
\begin{equation}
\begin{aligned}
\Delta E_{n'l'}^{\mathrm{spec}} &= \big[ F^0(u, n'l') - \bar{G}(u, n'l') \big] \\
&- \big[ F^0(\ell, n'l') - \bar{G}(\ell, n'l') \big].
\end{aligned}
\label{eq:despec}
\end{equation}
The summation term over $n'l'$ in Eq.~\eqref{eq:esic} explicitly handles this 
change to integer occupations by calculating the difference between the 
average-atom fractional population $N_{n'l'}$ and the chosen target integer 
configuration $N_{n'l'}^{\mathrm{spec}}$. This linear correction rectifies the 
specific quantum channel from the smeared thermal ensemble, shifting the line 
position to match the actual state of the spectator valence cage during 
emission.

For the unresolved Li-like $K\alpha$ and $K\beta$ satellite lines, the
contributions from distinct $2s$ and $2p$ spectator channels are
population-weighted by their relative abundance within the Li-like
sub-ensemble. Expressed through the joint configuration probabilities, the
normalized statistical weights for these individual spectator channels are
given by:
\begin{align}
w_{2s}^{\mathrm{spec}} &= \frac{P(2,1,0)}{P(2,1,0)+P(2,0,1)},
\label{eq:w_2s_spec} \\
w_{2p}^{\mathrm{spec}} &= \frac{P(2,0,1)}{P(2,1,0)+P(2,0,1)}.
\label{eq:w_2p_spec}
\end{align}
These weights are explicitly applied to construct the average composite
transition energy of the total spectrum where:
\begin{equation}
\bar{E}_{u \to \ell}^{\mathrm{SIC}} = w_{2s}^{\mathrm{spec}} 
E_{u \to \ell}^{\mathrm{SIC}}(2s) + w_{2p}^{\mathrm{spec}} 
E_{u \to \ell}^{\mathrm{SIC}}(2p).
\end{equation}
Furthermore, because the static plasma continuum shift is already
self-consistently embedded within $E_{u \to \ell}^{\mathrm{SIC}}$ through the
converged NPA potential, the free-electron polarization correction $\Delta
E_{\mathrm{pol}}$ listed in Table~\ref{tab:mono_pol} is omitted from
Eq.~\eqref{eq:esic}. This omission avoids any double-counting of
free-electron screening effects. While the dynamic re-polarization of the
free-electron sea to the transient $(u, \ell)$ electron--hole excitation is
not re-iterated self-consistently, the transition conserves net ionic charge
within the Wigner--Seitz cell, leaving the long-range monopole screening
unchanged. Consequently, the residual differential continuum relaxation is
small compared to the large intra-atomic Slater corrections ($+5$ to
$+17~\mathrm{Ry}$) captured by Eq.~\eqref{eq:esic}, whereas the short-range
hybridization of the extended $3p$ tail near the Mott threshold is treated
explicitly in Sec.~\ref{sec:tb_mott}.

For rapid semi-analytic benchmarking, the numerical orbitals $P_{nl}(r)$ in
Eqs.~\eqref{eq:esic}--\eqref{eq:despec} may also be replaced with NPA-fitted
hydrogenic radial functions. These are parameterized using the mean radius of
the NPA orbital $nl$, denoted by $\langle r_{nl}\rangle_{\mathrm{npa}}$, which
yields calibrated effective nuclear charges via:
\begin{equation}
Z_{nl} = \frac{3n^2 - l(l+1)}{2\langle r_{nl}\rangle_{\mathrm{npa}}}.
\label{eq:zeff_hyd}
\end{equation}

Because the converged NPA wavefunctions are evaluated at a variational 
Kohn-Sham total-energy minimum, first-order changes in level occupations
induce only second-order perturbations in the underlying spatial 
eigenfunctions. Consequently, evaluating the dipole matrix elements 
$\langle \ell \vert r \vert u \rangle$ directly using the raw, 
unmodified NPA orbitals introduces negligible 
spectroscopic error, while circumventing the multi-center non-orthogonal 
overlap corrections required in standard total-energy schemes.

Hence, in the optically thin local thermodynamic equilibrium (LTE) limit, relative
spontaneous emission intensities scale as:
\begin{equation}
I_{u \to \ell} \propto W_{\mathrm{ion}} \frac{\max(l_u, l_\ell)}{2l_u + 1}
g_u f_u \big(E_{u \to \ell}^{\mathrm{SIC}}\big)^3 
\big\lvert \langle \ell \vert r \vert u \rangle \big\rvert^2,
\label{eq:rel_int}
\end{equation}
where $g_u = 2(2l_u + 1)$ and $\langle \ell \vert r \vert u \rangle =
\int_0^\infty r\,P_\ell(r) P_u(r)\,dr$. 
The spectroscopic charge-state weight $W_{\mathrm{ion}}$ is formally defined 
as the total statistical probability of realizing an unperturbed core-spectator 
configuration within the allowed subshell manifold $\mathcal{C}_{\mathrm{ion}}$ 
of the target charge state. For instance,
\begin{eqnarray}
\mathcal{C}_{\text{H-like {\it ion}}} & = & \{(1,0,0)\}  \nonumber \\
\mathcal{C}_{\text{He-like {\it ion}}} & = & \{(2,0,0)\} \nonumber \\ 
\mathcal{C}_{\text{Li-like {\it ion}}}  & = & \{(2,1,0), (2,0,1)\}. 
\end{eqnarray}
Thus,
\begin{equation}
W_{\mathrm{ion}} = \sum_{(N_{1s}, N_{2s}, N_{2p}) \in \mathcal{C}_{\mathrm{ion}}}
P(N_{1s}, N_{2s}, N_{2p}),
\label{eq:w_ion_def}
\end{equation}
where $P(N_{1s}, N_{2s}, N_{2p})$ is the joint probability of finding an
unperturbed core configuration with exactly $N_{nl}$ electrons in each
respective subshell. Because each single-particle state is populated
independently via the NPA Fermi factors $f_{nl}$ (the single-electron
fractional occupations defined in Eq.~\ref{eq:fermi_occ}), this joint
configuration probability factorizes into a product of distinct binomial
subshell distributions:\begin{align}
P(N_{1s}, N_{2s}, N_{2p}) &= \left[ \binom{2}{N_{1s}} f_{1s}^{N_{1s}}
(1-f_{1s})^{2-N_{1s}} \right] \nonumber \\
&\times \left[ \binom{2}{N_{2s}} f_{2s}^{N_{2s}}
(1-f_{2s})^{2-N_{2s}} \right] \nonumber \\
&\times \left[ \binom{6}{N_{2p}} f_{2p}^{N_{2p}}
(1-f_{2p})^{6-N_{2p}} \right].
\label{eq:joint_prob}
\end{align}
The joint probability distribution in Eq.~\eqref{eq:joint_prob} is 
normalized. That is,
 $$\sum_{\{N\}} P(\{N\}) = 1\; \mbox{with}\; 
\sum_{\{N\}} N_{nl}\,P(\{N\}) = g_{nl} f_{nl}.$$ 
Hence, unfolding the fractional average-atom ensemble 
into discrete integer microstates strictly preserves global particle 
conservation and charge neutrality. Moreover, because 
all dipole matrix elements $\langle \ell \vert r \vert u \rangle$ are evaluated 
within a single orthonormal set of converged NPA Kohn--Sham radial eigenstates, 
weighting each mutually exclusive configuration channel by $W_{\mathrm{ion}}$ 
preserves spectral weight completeness and respects the Thomas--Reiche--Kuhn 
$f$-sum rule (up to the small kinematic ratio $E_{u \to \ell}^{\mathrm{SIC}} / 
\Delta E_{\mathrm{raw}}$).

To illustrate this statistical mapping numerically, consider first the
Li-like titanium plasma regime at $T_e = 1.20~\mathrm{keV}$ at its
Mott-onset. The converged NPA single-electron Fermi occupations are $f_{1s}
= 0.86107$, $f_{2s} = 0.10133$, and $f_{2p} = 0.09740$. For a
spectroscopically pure Li-like configuration---defined by an intact $1s^2$
core ($N_{1s}=2$) and exactly one valence electron across the $n=2$ manifold
($N_{2s}+N_{2p}=1$)---the charge-state weight sums over both the $2s^1
2p^0$ and $2s^0 2p^1$ active channels:
\begin{equation}
W_{\mathrm{Li\text{-}like}} = P(2, 1, 0) + P(2, 0, 1).
\label{eq:w_li_ex}
\end{equation}
Evaluating these distinct configuration components yields:
\begin{enumerate}
    \item $1s^2 2s^1 2p^0$ component:
    \begin{align}
    P(2, 1, 0) &= f_{1s}^2 \left[ 2f_{2s}(1-f_{2s}) \right] (1-f_{2p})^6
    \nonumber \\
    &\approx 0.0730,
    \end{align}
    \item $1s^2 2s^0 2p^1$ component:
    \begin{align}
    P(2, 0, 1) &= f_{1s}^2 (1-f_{2s})^2 \left[ 6f_{2p}(1-f_{2p})^5 \right]
    \nonumber \\
    &\approx 0.2119.
    \end{align}
\end{enumerate}

Combining these independent valence channels yields a total spectroscopic 
contribution of $W_{\mathrm{Li\text{-}like}} \approx 0.0730 + 0.2119 = 
0.2848$ ($28.48\%$).

Conversely, in the nominal He-like titanium plasma regime at $T_e =
1.65~\mathrm{keV}$ (iteration 63), the highly compressed environment yields
lower bound-state core occupations of $f_{1s} = 0.51208$, $f_{2s} =
0.05149$, and $f_{2p} = 0.05046$. Reconstructing the pure closed-shell
He-like spectroscopic weight ($1s^2 n=2^0$) requires a populated core and
a completely vacant valence shell:
\begin{eqnarray}
W_{\mathrm{He\text{-}like}} &=& P(2, 0, 0) \\
&=& f_{1s}^2 (1-f_{2s})^2 (1-f_{2p})^6 \approx 0.1729 \,\, (17.29\%).  \nonumber
\label{eq:w_he_ex}
\end{eqnarray}

\begin{table}[t]
\caption{Reconstructed spectroscopic core charge-state weights $W_{\mathrm{ion}}$
extracted via independent binomial distributions of the converged NPA Fermi 
factors for compressed titanium plasma under three conditions (as in 
Table~\ref{tab:mono_pol}).}
\label{tab:charge_state_weights}
\begin{ruledtabular}
\begin{tabular}{lcccccc}
Plasma & $f_{1s}$ & $f_{2s}$ & $f_{2p}$ & $W_{\rm H\text{-}like}$ & 
$W_{\mathrm{He\text{-}like}}$  & $W_{\mathrm{Li\text{-}like}}$ \\
    &  &  &  & ($1s^1 2^0$) &($1s^2 2^0$) & ($1s^2 2^1$)\\
\hline
Li-like & 0.86107 & 0.10133 & 0.09740 & 0.1045 & 0.3238 & 0.2848 \\
He-like & 0.51208 & 0.05149 & 0.05046 & 0.3295 & 0.1729 & 0.0739 \\
H-like  & 0.18490 & 0.03074 & 0.03051 & 0.2351 & 0.0256 & 0.0067 \\
\end{tabular}
\end{ruledtabular}
\end{table}

Lastly, in the high-temperature H-like titanium plasma regime at $T_e =
2.50~\mathrm{keV}$, extreme thermal ionization significantly strips the
bound core, dropping the basic Fermi factors down to $f_{1s} = 0.185$,
$f_{2s} = 0.0307$, and $f_{2p} = 0.0305$. The pure unperturbed H-like
emission weight ($1s^1 n=2^0$) is reconstructed by factoring a single core
electron against a completely empty valence cage:
\begin{align}
W_{\mathrm{H\text{-}like}} &= P(1, 0, 0) \nonumber \\
&= 2f_{1s}(1-f_{1s}) (1-f_{2s})^2 (1-f_{2p})^6.
\label{eq:w_h_ex}
\end{align}
The probability of maintaining a singly occupied $1s$ core is $2f_{1s}$
$(1-f_{1s}) \approx 0.3014$, while the vacant $n=2$ valence condition holds
at $(1-f_{2s})^2(1-f_{2p})^6 \approx 0.7498$. This yields a definitive
target spectroscopic weight of $W_{\mathrm{H\text{-}like}} \approx 0.2351$
($23.51\%$). Comprehensive results for the active population balances
for all three plasmas are summarized in
Table~\ref{tab:charge_state_weights}.

\section{Quantum Partial-Wave $T$-Matrix vs. Semiclassical Impact Broadening}
\label{sec:qm_broadening}
In cold, strongly coupled liquid-metal-like plasmas ($\Gamma_{ii} \gg 1$),
repulsive ion--ion correlations in $g_{ii}(r)$ and dynamical microfield
fluctuations strongly suppress $l=1$ dipolar Stark broadening~\cite{Boercker1987},
while collective ionic vibrations at the liquid Einstein frequency $\Omega_E$
satisfy $k u_{\mathrm{rms}} \ll 1$, placing Doppler motion deep in the
Dicke-narrowed Lamb--Dicke regime~\cite{DickeNarrowing}. Consequently,
collisional electron-impact broadening governs the Lorentzian core of the
spectral line shape (which is proportional to the imaginary part of the
two-particle response function).
While the ion-ion coupling parameter $\Gamma_{ii}$ can be unambiguously 
defined, its electron-electron ($\Gamma_{ee}$) and electron-ion ($\Gamma_{ei}$)
counterparts become physically ambiguous without introducing an effective 
electron temperature as $T_e \to 0$. This ambiguity arises because the 
characteristic kinetic energy of a degenerate electron fluid is governed by the 
quantum Fermi energy ($E_{\mathrm{F}}$) rather than the thermal kinetic energy 
$k_{\mathrm{B}}T_e$. To resolve this, a classical mapping procedure is 
implemented~\cite{PDW2000}
 that substitutes an effective temperature into the 
Coulomb coupling parameters, ensuring that the standard classical definition is
seamlessly recovered in the high-temperature thermal limit. Given this mapped 
$\Gamma_{ee}$, the scaling of the non-perturbative electron-ion coupling in a
multivalent system can be generalized as:
\begin{equation}
\Gamma_{ei} = \frac{Z^* e^2}{r_{\mathrm{ws}} k_{\mathrm{B}} T_e} = 
(Z^*)^{2/3}\Gamma_{ee},
\label{eq:gamma_ei}
\end{equation}
with the intermediate geometric cross-coupling parameter scaling as 
$\sqrt{\Gamma_{ee}\Gamma_{ii}}$. 

For the specific compressed titanium plasma conditions evaluated in this work, 
the free-electron coupling parameter remains weak ($\Gamma_{ee} \approx 
0.048 \ll 1$). However, due to the high ionic charge states ($Z^* \approx 
19$--$21$), the resulting electron-ion parameter scales up to substantial 
values of $\Gamma_{ei} \approx 0.35$--$0.40$, yielding a cross-coupling 
envelope of $\sqrt{\Gamma_{ee}\Gamma_{ii}} \sim 0.4$--$0.8$. Because 
$\Gamma_{ei}$ is significant, colliding free electrons undergo strong, 
non-perturbative distortion within the vicinity of the emitter core, breaking 
the basic validity conditions of standard semiclassical perturbation theories.

In the semiclassical Bethe--Baranger--Griem impact 
approximation~\cite{Baranger1958, KolbGriem1958}, the Lorentzian full width 
at half maximum (FWHM) of an isolated emitter transition $u \to \ell$ is 
approximated via dipole-allowed collisional phase interruptions on the upper 
state $u = (n_u, l_u)$:
\begin{equation}
\gamma_e^{\mathrm{sc}} = \frac{16\sqrt{\pi}}{3} 
\frac{\bar{n}_e  n_u^2}{Z_u^2 \sqrt{T_e}} \big[ 5n_u^2 + 1 - 3l_u(l_u+1) \big]
\ln\left(\frac{\lambda_{\mathrm{D}}}{b_{\min}}\right).
\label{eq:gam_sc}
\end{equation}
Here a Coulomb logarithm is used, with the screening length usually taken 
as $\lambda_{\mathrm{D}} = \sqrt{T_e / (8\pi\bar{n}_e)}$ and the lower bound 
impact parameter set to $b_{\min} = \max(n_u^2 / Z_u, T_e^{-1/2})$; the latter acts 
as the empirical strong-collision cutoff typically required in such 
semiclassical theories.

To eliminate these ad-hoc impact-parameter cutoffs and rigorously capture 
penetrating low-$l$ collisions, we evaluate the quantum electron-impact 
Lorentzian FWHM $\gamma_{u\ell}^{\mathrm{QM}}$ in the Markovian impact limit 
($\lvert \omega - \omega_{u\ell} \rvert \ll k_{\mathrm{B}} T_e$) directly from 
the on-shell partial-wave $T$-matrices~\cite{Baranger1958,Iglesias1983}:
\begin{equation}
\gamma_{u\ell}^{\mathrm{QM}} = 2 \int_0^\infty \frac{k^2\,dk}{\pi^2} \,
v(k) \, f_{\mathrm{FD}}(k)\big[1 - f_{\mathrm{FD}}(k)\big] \, 
\sigma_{\mathrm{brd}}(k).
\label{eq:gam_qm}
\end{equation}
Here the free-electron velocity is $v(k) = 2k$ in Rydberg atomic units, and 
the Fermi-Dirac distribution function $f_{\mathrm{FD}}(k) = [1 + 
\exp((k^2 - \mu^0)/T_e)]^{-1}$ incorporates both exact thermal weighting and 
state-dependent Pauli blocking. 

The momentum-dependent line-broadening cross-section, denoted as 
$\sigma_{\mathrm{brd}}(k)$, completely characterizes the total probability 
of collisional phase interruption. In terms of the partial-wave scattering 
matrices $S_l^{(u,\ell)}(k) = e^{2i\delta_l^{(u,\ell)}(k)} = 1 - 
2ik\,T_l^{(u,\ell)}(k)$, this cross-section decomposes into elastic 
difference scattering across all angular momentum channels ($l = 0, \dots, 
l_{\max}$) and $\Delta n = 0$ dipolar inelastic quenching channels 
($3p \leftrightarrow 3s, 3d$):
\begin{equation}
\sigma_{\mathrm{brd}}(k) = \frac{4\pi}{k^2} \sum_{l=0}^{l_{\max}}
(2l + 1) \sin^2\big[\Delta\delta_l^{\mathrm{el}}(k)\big] 
+ \sigma_{\mathrm{inel}}(k).
\label{eq:sig_broad}
\end{equation}

\subsection{Inclusion of  Multiple-Ion electron-impact broadening}
\label{subsec:multi_ion}
While the traditional partial-wave $T$-matrix approach 
captures multiple  scattering of an electron from \textit{a single emitter}
screened by the unbound electrons, 
it models an uncorrelated subsystem of ions and implicitly 
assumes the static ion-ion structure factor $S_{ii}(k)$ to be unity. 
As seen in Fig.~\ref{fig:Li-likegrsk}, in highly compressed, strongly coupled
 liquid-metal plasmas where $\Gamma_{ii} 
\gg 1$, the single-ion scatterer model must be generalized to include coherent 
multiple-ion scattering of electrons by utilizing the actual ion-ion structure factor 
provided by the self-consistent NPA framework.

To capture full multi-center quantum interferences without introducing 
unphysical numerical noise in computed high-order partial-wave scattering 
channels, we truncate the coherent cross-channel matrix elements to the physical 
quadrupole boundary ($|\ell_1 - \ell_2| \le 2$) for the lowest, converged 
angular momentum states ($\ell \le 2$). Higher-order channels ($\ell \ge 3$) 
are assumed to be sufficiently randomized that we can take their average 
cross-channel effects to be negligible. This simplifies the modified elastic
 line-broadening cross-section to a numerically convenient and stable
 representation:
\begin{eqnarray}
\sigma_{\mathrm{brd}}^{\mathrm{multi}}(k) & = & \sigma_{\mathrm{brd}}(k) 
+ \frac{4\pi}{k^2} \sum_{\ell,\ell'}^{\mathrm{core}} (2\ell+1)(2\ell'+1) \times \\
 & &
\sin(\Delta\delta_\ell)\sin(\Delta\delta_{\ell'})
\cos(\Delta\delta_\ell - \Delta\delta_{\ell'}) \, \tilde{S}_{\ell\ell'}(k). \nonumber
\label{eq:sig_multi_quad}
\end{eqnarray}
Here the modified correlated screening term isolates the net fluid density 
fluctuations across the Legendre integration interval:
\begin{eqnarray}
\tilde{S}_{\ell\ell'}(k)& = &\frac{1}{2} \int_0^\pi P_\ell(\cos\theta) P_{\ell'}(\cos\theta) \times \\
  & &\Big[ S_{ii}\big(2k\sin(\theta/2)\big) - 1.0 \Big] 
\sin\theta \, d\theta.   \nonumber
\label{eq:s_llp_diff}
\end{eqnarray}
Equation~\eqref{eq:sig_multi_quad} preserves exact backward compatibility; i.e., 
if the medium becomes an uncorrelated gas ($S_{ii}(q) \to 1.0$), the net 
diffraction modulation matrix vanishes analytically ($\tilde{S}_{\ell\ell'} \to 
0$), recovering the isolated single-site theory.

To evaluate the single-site scattering matrices required for this calculation,
 we utilize the converged NPA continuum radial wavefunctions 
$\chi_{kl}(r) \sim \sin(kr - l\pi/2 + \delta_l^{\mathrm{NPA}}(k))$. The 
distorted-wave elastic phase-shift difference $\Delta\delta_l^{\mathrm{el}}(k) 
= \delta_l^{(3p)}(k) - \delta_l^{(1s)}(k)$ is evaluated as in the standard
 theory of quantum collisions
~\cite{DavisBlaha1975,Iglesias1983} using the 
 bound-state electrostatic difference potential:
\begin{equation}
\Delta\delta_l^{\mathrm{el}}(k) = -\frac{1}{k} \int_0^\infty
\chi_{kl}^2(r) \, \Delta V_{3p - 1s}(r) \, dr.
\label{eq:ddel_qm}
\end{equation}
Here the spatial core difference potential is given by:
\begin{equation}
\Delta V_{3p - 1s}(r) = 2 \int_0^\infty
\frac{P_{3p}^2(r') - P_{1s}^2(r')}{r_>} \, dr'.
\label{eq:v_diff}
\end{equation}
High-momentum contributions sitting above the numerical grid cutoff $k_{\max}$ 
are subsequently included analytically by matching the $k^{-2}$ Born scaling of 
the cross-section against the decaying Maxwellian tail of the plasma.

It is instructive to ground our quantum partial-wave implementation in the 
broader context of finite-temperature field theory. Early field-theoretic 
formulations of the plasma dielectric response function, such as the  
work by Dharma-wardana~\cite{CDWPhysica78}, explicitly mapped the 
electron-ion interaction vertex onto eight distinct physical and exchange 
scattering channels. While our distorted-wave impact model 
isolates a single channel (the direct phase-disruption channel) for line 
broadening, the remaining seven field-theoretic channels are largely  
incorporated within the electronic structure calculation of the Neutral 
Pseudo-Atom model.

\begin{table*}[t]
\caption{Summary of $3p \to 1s$ line positions, tight-binding (TB) cage
parameters, and quantum partial-wave electron-impact linewidths (all energies
and FWHM in $\mathrm{Ry}$) for compressed Titanium. For each plasma, the first
row presents the coherent multi-ion diffraction result using the full liquid
structure factor $S_{ii}(k)$ with cross-channel coupling retained to quadrupole
order ($|\ell_1-\ell_2| \le 2$) and PMF-calibrated first-shell cage disorder
($r_{\mathrm{nn}} = 1.72\,r_{\mathrm{ws}}$), while the second row shows the
single-site baseline ($S_{ii}(q) = 1$). In the Li-like single-site row,
$\Gamma_{\mathrm{TB}}^{\mathrm{num}} = 1.601~\mathrm{Ry}$ is evaluated at the
same $r_{\mathrm{nn}} = 1.72\,r_{\mathrm{ws}}$ shell (using bulk equipartition)
for direct comparison; in a truly uncorrelated fluid ($g_{ii}(r) = 1$,
$r_{\mathrm{nn}} \approx 2.0\,r_{\mathrm{ws}}$), exponential orbital decay
($e^{-\alpha\Delta R} \approx 0.36$) reduces both TB band splitting and
$\Gamma_{\mathrm{TB}}^{\mathrm{num}}$ to $\sim 0.5$--$0.6~\mathrm{Ry}$,
rendering TB shifts and broadening negligible.}
\label{tab:master_summary}
\begin{ruledtabular}
\begin{tabular}{lccccccccc}
Case ($Z^*$, $T_e$) & Mode & $E_{\mathrm{raw}}$ & $E_{\mathrm{SIC}}^{\mathrm{hyd}}$ 
& $E_{\mathrm{SIC}}^{\mathrm{num}}$ & $\langle r_{3p}\rangle/r_{\mathrm{ws}}$ 
& $\Gamma_{\mathrm{TB}}^{\mathrm{num}}$ & $\gamma_e^{\mathrm{QM}}$ 
& $\gamma_e^{\mathrm{QM,TB}}$ & $\Gamma_{\mathrm{tot}}^{\mathrm{QM}}$ \\
\hline
He-like ($20.01$, $1.65~\mathrm{keV}$)
& Multi-Ion   & 418.11 & 421.98 & 422.02 & 0.511 & 0.000 & 1.943 & 1.943 & 1.943 \\
& Single-Site & 418.11 & 421.98 & 422.02 & 0.511 & 0.000 & 2.913 & 2.913 & 2.913 \\
\hline
H-like ($21.00$, $2.50~\mathrm{keV}$)
& Multi-Ion   & 422.42 & 433.31 & 433.34 & 0.545 & 0.000 & 2.655 & 2.655 & 2.655 \\
& Single-Site & 422.42 & 433.31 & 433.34 & 0.545 & 0.000 & 3.874 & 3.874 & 3.874 \\
\hline
Li-like ($19.11$, $1.20~\mathrm{keV}$)
& Multi-Ion   & 407.22 & 424.27 & 424.21 & 0.777 & 0.955 & 6.410 & 7.990  & 8.111  \\
& Single-Site & 407.22 & 424.27 & 424.21 & 0.777 & 1.601 & 9.127 & 11.377 & 11.614 \\
\end{tabular}
\end{ruledtabular}
\end{table*}

Several physical insights emerge from a comparative analysis of the 
results summarized in Table~\ref{tab:master_summary}. 
First, the introduction of coherent multiple-ion scattering induces a robust, 
systematic line-narrowing effect across all three highly compressed plasmas
studied here, with the total Voigt envelope collapsing by  $20\%$ to $33\%$. 
In the low-temperature Li-like state ($T_e = 1.20$~keV), this behavior is 
governed by the massive suppression of long-range density fluctuations in the 
forward direction ($S_{ii}(0) \to 0.0009$), which effectively quenches the 
small-angle collisional phase interruptions that dominate the isolated 
single-site widths of standard theory.

Second, the coherent narrowing remains exceptionally potent even in the hotter 
He-like ($33\%$ narrowing) and H-like ($31.5\%$ narrowing) regimes, despite 
the increased thermal agitation of the free electron cloud. For the H-like case, 
extreme structural compression forces a massive coordination shell peak 
($S_{ii}(q) \approx 3.76$) while the $S(k)$ peak of the He-like case reaches $\sim 3.5$, reflecting highly dense, strongly coupled short-range 
electrostatic correlations. As the continuum electron momentum $k$ expands at high 
temperatures, the integration pathways sweep past this primary shell and sample the 
broad, high-$k$ asymptotic tail of the fluid structure. Because $S_{ii}(k)$ drops 
slightly below unity across this broad high-momentum zone on its path to 
leveling out to unity, it systematically dampens the integrated scattering
 cross-sections. 

A final conceptual distinction must be made regarding our choice of level 
occupations across the shift and width calculations. While the single-particle 
line position is optimally evaluated at a fictitious, half-integer occupied 
Slater transition state to capture adiabatic total-energy relaxation up to 
third order, the dynamical impact broadening cross-section $\sigma_{\mathrm{brd}}(k)$ 
is calculated using the real, unperturbed initial unit or zero 
occupations. This is physically required because the fast, colliding plasma 
electrons experience the instantaneous, unperturbed charge density of the initial 
state during the collision process, rather than the Slater transition state which
is a calculational device introduced to avoid the calculation of two electronic
configurations near computationally demanding pressure-ionization regimes.
 Evaluating the line shifts via the transition state and 
the line widths via the exact initial microstate configurations maintains strict 
thermodynamic and optical consistency.

\section{Disordered Tight-Binding Cage Broadening and Mott Signature}
\label{sec:tb_mott}
When compression pushes the outermost bound orbital (e.g., the $3p$ orbital in the 
Li-like Ti plasma studied here) into overlap with the nearest-neighbor 
coordination shell ($\langle r_{3p}\rangle / r_{\mathrm{ws}} \gtrsim 0.55$, at 
spacing $r_{\mathrm{nn}} \approx 1.6 to 1.7 \, r_{\mathrm{ws}}$ with $N_c \approx 
8$--$12$, as determined by the volume under the first peak of $g_{ii}(r)$), 
the emitter $3p$ orbitals hybridize with those of neighboring ions 
via head-on $\sigma$-bonds ($V_{pp\sigma}, S_{pp\sigma}$) and transverse 
$\pi$-bonds ($V_{pp\pi}, S_{pp\pi}$), where $V$ and $S$ denote the interaction and 
overlap integrals, respectively.
 
Whereas the electronic states in an ordered crystal split into separate longitudinal 
($\sigma$) and transverse ($\pi$) sub-bands, an isotropic spherical distribution 
of neighbors in a dense plasma preserves threefold $T_{1u}$ ($p$-shell) symmetry 
via Slater--Koster rotational averaging ($\langle \ell_\alpha^2 \rangle = 1/3$). 
Each Cartesian emitter orbital couples to its symmetric cage partner with a single 
isotropic root-mean-square L\"{o}wdin hopping amplitude:
\begin{equation}
t_{\mathrm{rms}} = \sqrt{\frac{1}{3} t_{pp\sigma}^2 + \frac{2}{3} t_{pp\pi}^2},
\qquad W_{\mathrm{TB}} = 2\sqrt{N_c} \, t_{\mathrm{rms}},
\label{eq:trms_wb}
\end{equation}
where $t_{pp\sigma,\pi} = V_{pp\sigma,\pi}(1 - S_{pp\sigma,\pi}) / 
(1 - S_{pp\sigma,\pi}^2)$ is evaluated directly from two-center cylindrical 
integrals of the numerical NPA orbital $P_{3p}(r)$ and potential $V_{\mathrm{KS}}(r)$. 
In a hot, strongly coupled liquid-metal plasma, two forms of structural and 
electronic disorder shape the resulting emission profile:

1. \textbf{Diagonal (Anderson) Disorder:} Thermal fluctuations in ionic 
charge states and local cage potentials detune neighbor site energies 
$\varepsilon_j$ relative to $\varepsilon_0$. Neighbors detuned beyond the 
hopping energy scale ($\lvert \varepsilon_j - \varepsilon_0 \rvert > t_{\mathrm{rms}}$) 
decouple via partial Anderson localization, restricting resonant hybridization 
to an effective subset $N_{\mathrm{res}} = p_{\mathrm{res}} N_c$ ($p_{\mathrm{res}} 
\approx 0.5$) and yielding quadrature participation $N_{\mathrm{eff}} = 
\sqrt{p_{\mathrm{res}} N_c}$. Balancing spatial delocalization 
($r_{\mathrm{nn}}^2 / \langle r_{3p}^2\rangle$) against site-sharing 
normalization $(1 + N_{\mathrm{eff}} f_{\mathrm{hop}})^{-1}$ renormalizes 
the per-atom electron-impact width by:
\begin{equation}
\gamma_e^{\mathrm{QM,TB}} = \gamma_e^{\mathrm{QM}} \,
\frac{1 + N_{\mathrm{eff}} f_{\mathrm{hop}} \big(r_{\mathrm{nn}}^2 / 
\langle r_{3p}^2 \rangle\big)}{1 + N_{\mathrm{eff}} f_{\mathrm{hop}}},
\label{eq:gam_tb_renorm}
\end{equation}
where $f_{\mathrm{hop}} = [\frac{1}{3}S_{pp\sigma}^2 + \frac{2}{3}S_{pp\pi}^2] 
(W_{\mathrm{TB}} / 2\Delta E_{\mathrm{gap}})^2$ incorporates the site-sharing effects.

2. \textbf{Off-Diagonal (Structural) Disorder:} Collective cage vibrations at 
the liquid Einstein frequency $\Omega_E$ introduce transient (quasi-static) 
``bond-length'' variations $\delta r_{\mathrm{nn}}$ distinct from static Friedel 
screening oscillations that determine the shell structure seen in $g_{ii}(r)$. Under 
the strongly coupled fluid regime ($\Gamma_{ii} \gg 1$), traditional inter-ionic 
pair potentials based on macroscopic pseudopotentials neglect the highly 
localized, non-local resonant interactions that emerge when the inner bound 
orbitals of an emitter and a perturber ion undergo real-space overlap and interact
with each other. 

To evaluate the inhomogeneous structural width $\Gamma_{\mathrm{TB}}$ without 
adjustable parameters, we extract the root-mean-square nearest-neighbor 
bond-length fluctuation $\sigma_R = \langle (\Delta R)^2 \rangle^{1/2}$ directly 
from the first coordination peak of the NPA ion-ion pair-distribution function 
$g_{ii}(R) = \exp[-V_{\mathrm{mf}}(R)/T_i]$, where $V_{\mathrm{mf}}(R)$ is 
the many-body potential of mean force. Expanding $V_{\mathrm{mf}}(R)$ 
harmonically around the first-shell minimum at $R = r_{\mathrm{nn}}$ 
($r_{\mathrm{nn}} \approx 1.72\,r_{\mathrm{ws}}$ in the Li-like plasma, 
Fig.~\ref{fig:Li-likegrsk}) yields an effective radial bond stiffness:
 \begin{equation}
k_{\mathrm{eff}} = \partial^2 V_{\mathrm{mf}}/\partial R^2|_{r_{\mathrm{nn}}} 
= -(T_i/g_{\max})\,\partial^2 g_{ii}/\partial R^2|_{r_{\mathrm{nn}}}.
\end{equation}
 By  classical equipartition along the inter-ionic bond axis ($\frac{1}{2} 
k_{\mathrm{eff}} \sigma_R^2 = \frac{1}{2} T_i$), the bond-length variance 
maps directly onto the Gaussian curvature of the first $g_{ii}(R)$ shell:
\begin{equation}
\sigma_R = \sqrt{\frac{T_i}{k_{\mathrm{eff}}}} = 
 -\left[\frac{\partial^2 g_{ii}(R)}{g_{\max}\partial R^2}
\right]^{-1/2}_{R=r_{\mathrm{nn}}}  
= \frac{\Delta R_{\mathrm{FWHM}}}{\sqrt{8 \ln 2}},
\label{eq:sigma_r_pmf}
\end{equation}
where $\Delta R_{\mathrm{FWHM}}$ is the full width at half maximum of the 
first coordination peak above background (giving $\sigma_R \approx 0.15\,
r_{\mathrm{ws}} \approx 0.19~a_0$ for Li-like Ti). Note that $\sigma_R$ 
already represents the relative pair-separation fluctuation ($\sigma_R^2 = 
2 u_{1\mathrm{D}}^2 = \frac{2}{3} u_{\mathrm{rms}}^2$ for 
uncorrelated single-ion displacements).

Linearizing the L\"{o}wdin hopping integral around $r_{\mathrm{nn}}$ yields 
per-bond fluctuations $\delta t_{\mathrm{rms}} \approx \lvert \partial 
t_{\mathrm{rms}}/\partial R \rvert_{r_{\mathrm{nn}}} \sigma_R$. Summing 
independently over the $N_c$ nearest neighbors gives the inhomogeneous 
Gaussian FWHM:
\begin{equation}
\Gamma_{\mathrm{TB}} = \sqrt{8 \ln 2} \, \sqrt{N_c} \, 
\left| \frac{\partial t_{\mathrm{rms}}(R)}{\partial R} \right|_{R=r_{\mathrm{nn}}} 
\sigma_R.
\label{eq:gamma_tb_eval}
\end{equation}
Here the factor $\sqrt{8 \ln 2} \approx 2.3548$ converts the standard 
deviation into the full width at half maximum.

The tight numerical correspondence between the full quantum NPA calculation and the 
semi-analytic hydrogenic models can be understood through a simple scaling 
behavior. For localized atomic orbitals at large radii, the two-center overlap 
and the TB interaction parameters decay exponentially with the core separation 
distance, obeying $t_{\mathrm{rms}}(R) \propto e^{-\alpha R}$, where $\alpha$ acts 
as the effective radial decay parameter of the outer $3p$ orbital ($\alpha \approx 
\sqrt{|\varepsilon_{3p}|} = 2.832~a_0^{-1}$). Evaluating the coordinate derivative 
maps the interaction gradient directly onto its absolute magnitude via 
$|\partial t_{\mathrm{rms}} / \partial R| = \alpha t_{\mathrm{rms}}$. Substituting 
this exponential derivative rule back into Eq.~(\ref{eq:gamma_tb_eval}) groups 
the parameters self-consistently:
\begin{equation}
\Gamma_{\mathrm{TB}} = \sqrt{8 \ln 2} \left[ \sqrt{N_c} \, t_{\mathrm{rms}} \right] 
\alpha \, \sigma_R = \sqrt{2 \ln 2} \, W_{\mathrm{TB}} \, \alpha \, \sigma_R,
\label{eq:gamma_tb_exponential}
\end{equation}
where $W_{\mathrm{TB}} = 2\sqrt{N_c} t_{\mathrm{rms}}$ is the total hopping bandwidth. 

Plugging the PMF-based pair-bond fluctuation ($\sigma_R = 0.211~a_0$) and 
Mott-onset Li-like parameters ($W_{\mathrm{TB}} = 1.3571~\mathrm{Ry}$, $\alpha = 
2.832~a_0^{-1}$) into Eq.~(\ref{eq:gamma_tb_exponential}) yields $\alpha \sigma_R 
\approx 0.598$ and $\Gamma_{\mathrm{TB}}^{\mathrm{num}} = 0.955~\mathrm{Ry}$ 
($1.1774 \times 1.3571 \times 0.598$). This reveals that at the pressure-ionization 
threshold boundary, the nearest-neighbor bond-length fluctuation remains 
comparable to the characteristic exponential decay length of the overlapping 
electronic wavefunctions ($\sigma_R \sim 0.6\,\alpha^{-1}$), providing a simple, 
self-scaling physical picture of the lineshift and linewidth across the Mott 
transition.For the deeply localized He-like and H-like titanium plasmas, the tight 
core-localization of the bound states forces both $t_{\mathrm{rms}} \to 0$ and 
$\partial t_{\mathrm{rms}}/\partial R \to 0$, naturally recovering $\Gamma_{\mathrm{TB}} = 
0.000$~Ry. Conversely, for the Mott-onset Li-like plasma, this interaction gradient 
yields the substantial inhomogeneous disorder contribution 
$\Gamma_{\mathrm{TB}}^{\mathrm{num}} = 1.285$~Ry reported in our tabulation.

 Here, the electron subsystem is assumed sufficiently hot to bypass 
Fermi-edge singularity effects. The resulting hopping fluctuations generate the 
inhomogeneous width $\Gamma_{\mathrm{TB}}$ that convolves with the Lorentzian 
impact profile ($\gamma_e^{\mathrm{QM,TB}}$):
\begin{equation}
I(\omega) \propto \int_{-\infty}^{\infty} \frac{\gamma_e^{\mathrm{QM,TB}}/2\pi}%
{(\omega-\nu)^2+(\gamma_e^{\mathrm{QM,TB}}/2)^2} \, 
\frac{\exp\left( -2\nu^2 / \Gamma_{\mathrm{TB}}^2 \right)}%
{\Gamma_{\mathrm{TB}}\sqrt{\pi/2}} \, d\nu.
\label{eq:voigt_conv}
\end{equation}
Rather than evaluating the full frequency convolution integral numerically, the 
total Voigt FWHM can be accurately approximated via the semi-analytic 
relation~\cite{Olivero1977}:
\begin{equation}
\Gamma_{\mathrm{tot}}^{\mathrm{QM}} \approx 0.5346 \, \gamma_e^{\mathrm{QM,TB}} 
+ \sqrt{0.2166 \big(\gamma_e^{\mathrm{QM,TB}}\big)^2 + \Gamma_{\mathrm{TB}}^2},
\label{eq:voigt_tot}
\end{equation}
which reproduces the true numerical convolution width to within $0.02\%$ across 
all parameter regimes.

\section{Results and Discussion}
\label{sec:results}
In this section we review numerical results to illustrate our adaptation of
 finite-$T$ static DFT for constructing a DFT suitable for spectroscopy (DFTS). 
 We have avoided time-dependent methods and emphasized numerical
 simplicity coupled with rigorous adherence to the concepts of DFT
 implemented in the NPA approach.

\begin{figure*}[htbp]
\centering
\includegraphics[width=0.95\textwidth]{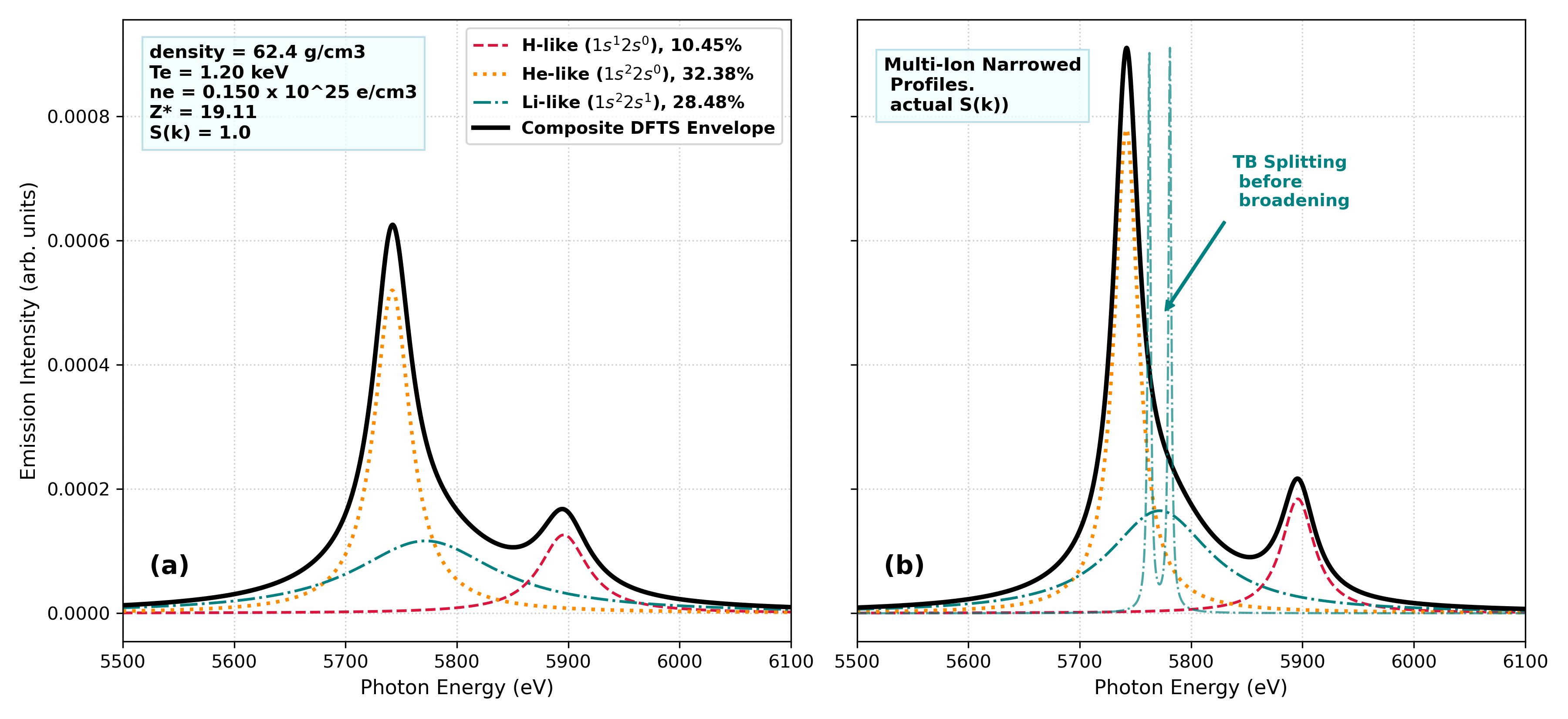}
\caption{(color online) The first-principles calculation of the NPA-DFTS spectrum for a 
$\sim13\times$ compressed Li-like ($Z^* = 19.11$) titanium plasma at 
$T_e = 1.2$~keV, $T_i = 20$~eV. Panel (a) electron-impact broadening via the 
isolated single-ion basic model where $S_{ii}(k)=1$. The outermost bound 
state ($3p$) sits at its Mott pressure-ionization threshold and hybridizes with 
neighboring perturbers in the first coordination shell.  When this is treated using
disordered tight-binding (TB) theory, the transition $3p \to 1s$ becomes split. 
This unbroadened TB doublet is shown (thin dot-dashed line) alongside the 
impact-broadened profile (thick dot-dashed line). Although the DFT $Z^*$ 
indicates a nominal Li-like plasma, the final spectrum is dominated by He-like 
emission features. Panel (b) displays  spectra evaluated using multiple-ion electron
 scattering with the full  $S_{ii}(k)$ as shown in Fig.~\ref{fig:Li-likegrsk} showing
 considerable line narrowing.} 
\label{Fig:Li-Ti-spec-comp}
\end{figure*}
 
Table~\ref{tab:master_summary} summarizes our numerical and semi-analytic
results across three representative compressed titanium plasma conditions as
detailed in Sec.~\ref{subsec:3-plasmas}, viz., H-like, He-like and Li-like titanium
plasmas, with the latter at a Mott transition threshold.
Across all three charge states, the 
analytic hydrogenic Slater model ($E_{\mathrm{SIC}}^{\mathrm{hyd}}$)
constructed by $\langle r_{nl}\rangle$-calibration reproduces
the full numerical NPA transition energies ($E_{\mathrm{SIC}}^{\mathrm{num}}$)
to within $0.01\%$--$0.03\%$, while correcting raw ensemble eigenvalue
differences ($E_{\mathrm{raw}}$) by $+3.9$ to $+17.0~\mathrm{Ry}$. In the
localized He-like and H-like plasmas, where $\langle r_{3p}\rangle /
r_{\mathrm{ws}} < 0.55$ and more than $97\%$ of the $3p$ charge resides
within $r_{\mathrm{ws}}$, inter-site hopping vanishes
 ($\Gamma_{\mathrm{TB}}^{\mathrm{num}}= 0$). In both these plasmas with
a well localized internal core,
 the cutoff-free quantum partial-wave
$T$-matrix widths ($\gamma_e^{\mathrm{QM}} = 2.913$ and $3.874~\mathrm{Ry}$)
exceed the semiclassical Bethe--Baranger estimates ($\gamma_e^{\mathrm{sc}}
= 2.105$ and $2.347~\mathrm{Ry}$) by $\sim 40\%$--$65\%$, reflecting
non-perturbative short-range multiple scattering at $\Gamma_{ei} \approx
0.35$--$0.40$ captured by the $T$-matrix.

Upon entering the Mott-onset in the Li-like plasma ($Z^* = 19.11$, 
$62.4~\mathrm{g/cm^3}$), the $3p$ state is pushed very close to
 the continuum threshold 
 ($\varepsilon_{3p}^{\mathrm{NPA}} = -0.175~\mathrm{Ry}$, 
$\langle r_{3p}\rangle /
r_{\mathrm{ws}} = 0.777$, with $20.5\%$ of its probability density
 extending outside $r_{\mathrm{ws}}$) as shown in Fig.~\ref{fig:Li-likegrsk}. 

This delocalization produces a threefold
spectroscopic signature of the approaching Mott transition:
\begin{enumerate}
\item \textbf{Enhanced Penetrating Phase-Shift Broadening:} Low-$l$ continuum
electrons experience a substantially larger spatial difference potential
$\Delta V_{3p-1s}(r)$, raising the isolated-ion quantum $T$-matrix width to
$\gamma_e^{\mathrm{QM}} = 9.127~\mathrm{Ry}$.
\item \textbf{Cage Delocalization and Disorder Broadening:} Multi-center
tight-binding hybridization amplifies the per-atom collisional width by
$24.7\%$ (to $\gamma_e^{\mathrm{QM,TB}} = 11.377~\mathrm{Ry}$ in the
single-ion ($S(k)=1$) calculation, and $7.990~\mathrm{Ry}$ with full $S_{ii}(k)$
diffraction), while adding $\Gamma_{\mathrm{TB}}^{\mathrm{num}} =
0.955~\mathrm{Ry}$ of inhomogeneous structural cage disorder broadening.
Combining these channels yields a consolidated Voigt FWHM of
$\Gamma_{\mathrm{tot}}^{\mathrm{QM}} = 11.460~\mathrm{Ry}$
($\approx 156~\mathrm{eV}$) in the single-ion limit and
$8.111~\mathrm{Ry}$ ($\approx 110~\mathrm{eV}$) under coherent multi-ion
scattering.
\item \textbf{Bonding--Antibonding Line Splitting:} Inter-site
hopping ($V_{pp\sigma} = -0.432~\mathrm{Ry}$, $V_{pp\pi} = -0.157~\mathrm{Ry}$)
splits the $3p \to 1s$ line into bonding and antibonding sub-bands separated
by $W_{\mathrm{TB}} = 1.357~\mathrm{Ry}$ ($423.53$ and $424.89~\mathrm{Ry}$).
While masked inside the broad collisional core at $T_e = 1.20~\mathrm{keV}$
($\gamma_e^{\mathrm{QM,TB}} > W_{\mathrm{TB}}$), this doublet splitting
provides a direct diagnostic signature that becomes spectroscopically
resolved in cooler, strongly coupled plasmas where collisional broadening
falls below the hopping bandwidth. It is hoped to present experimental examples
 of the appearance of such cage-hybridization doublets
in future studies.
\end{enumerate}
Table~\ref{tab:charge_state_weights} explicitly illustrates that when the 
thermodynamically defined average atom for the Li-like plasma is projected 
onto its spectroscopic emission states via DFTS, it decomposes into $\sim 10\%$ 
H-like, $32\%$ He-like, and $28\%$ Li-like individual configuration weights. 
The other plasma regimes display similar mixed charge-state compositions as 
delineated in the table. 

In the following, we display the calculated plots of the complete composite 
line-broadened emission profiles together with the explicit contributions of these 
three distinct charge-state emitters. To cleanly isolate the role of spatial fluid 
correlations, we first present the profiles calculated using the unperturbed, 
single-ion electron-impact theory ($S_{ii}(k)=1$), followed by the same 
spectra re-evaluated with our generalized multi-ion electron-impact diffraction 
framework ($S_{ii}(k) \neq 1$).

Figure~\ref{Fig:Li-Ti-spec-comp}, panel (a) shows the composite emission for the 
Mott-onset case of Li-like titanium plasma along with the explicit contributions of 
the underlying He-like, Li-like and H-like transitions, using the isolated single-ion
 electron-impact theory ($S_{ii}(k)=1$). Panel (b) 
displays the resulting spectral line shape when the full liquid structure factor 
$S_{ii}(k)$ calculated from the self-consistent NPA model is included.
The corresponding $S_{ii}(k)$ is displayed in 
Fig.~\ref{fig:Li-likegrsk}.

Crucially, within this Mott-onset regime, the inter-site multi-center 
tight-binding interaction splits the active $3p \to 1s$ transition into separate 
bonding and antibonding sub-bands separated by a hopping bandwidth of 
$W_{\mathrm{TB}} = 1.357~\mathrm{Ry}$ ($\approx 18.46$~eV). As shown by the 
explicit annotation arrow in Fig.~\ref{Fig:Li-Ti-spec-comp}(b), this doublet 
splitting remains  masked inside the broad collisional core when 
modeled with single-site impact broadening ($\Gamma_{\mathrm{tot}}^{\mathrm{QM}} 
= 11.61~\mathrm{Ry}$). However, under our multi-ion framework, the substantial 
line-narrowing effect drops the total Voigt core down to 
$\Gamma_{\mathrm{tot}}^{\mathrm{QM, multi}} = 8.11~\mathrm{Ry}$. This 
narrowing brings the underlying bonding-antibonding doublet splitting closer to 
experimental resolution, suggesting that cage-hybridization sub-bands may become 
spectroscopically detectable in slightly cooler, strongly coupled regimes where 
collisional broadening falls below the hopping bandwidth.

\begin{figure}[htbp]
\centering
\includegraphics[width=0.95\columnwidth]{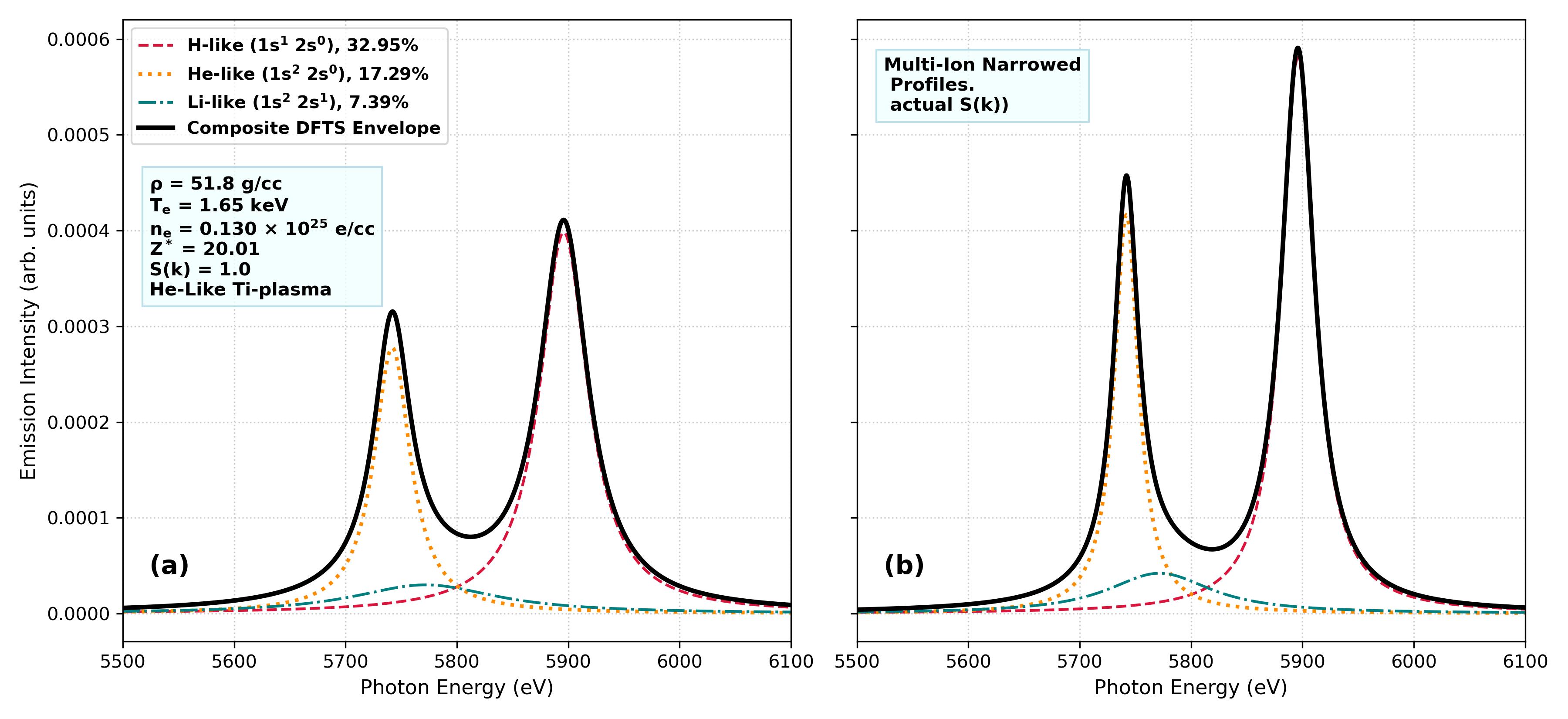}
\caption{(Color online) The theoretical NPA-DFTS spectrum for a $\sim11\times$ compressed 
He-like ($Z^* = 20.01$) titanium plasma at $T_e = 1.65$~keV, $T_i = 20$~eV, 
evaluating electron-impact broadening. (a) Single-ion electron scattering, with $S_{ii}(k)=1$. 
(b) Multi-ion diffraction framework  with the full NPA liquid structure factor. 
The outermost bound state ($3p$)  remains well localized within the core of the WS sphere. 
Hydrogenic emission features dominate over the parent He-like components once
 the static average-atom DFT eigenvalues are projected onto spectroscopic weights
appearing in DFTS.}
\label{Fig:He-Ti-spec-comp}
\end{figure}

\begin{figure}[htbp]
\centering
\includegraphics[width=0.95\columnwidth]{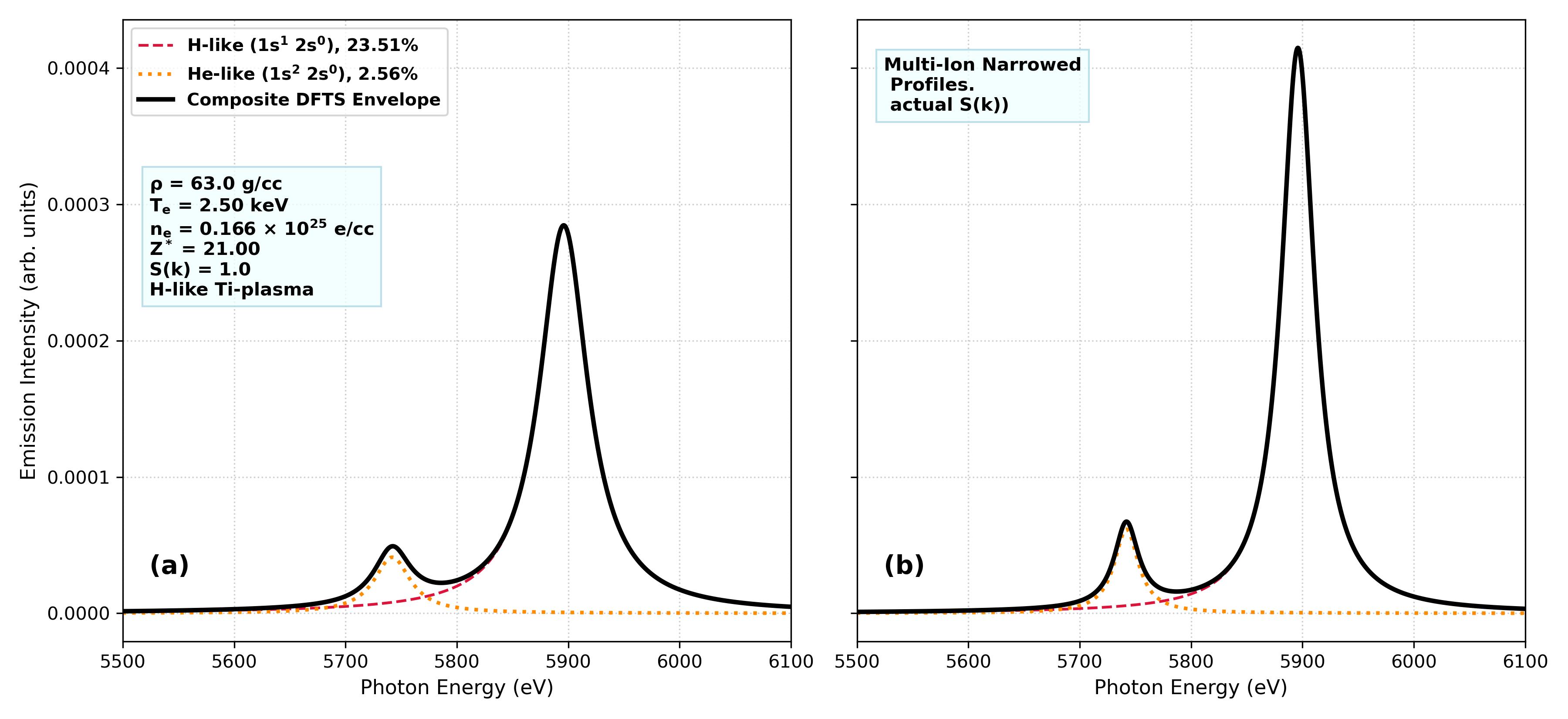}
\caption{(Color online) The theoretical NPA-DFTS spectrum for a $\sim13\times$ compressed 
H-like ($Z^* = 21.00$) titanium plasma at $T_e = 2.5$~keV, $T_i = 20$~eV, 
calculated with full multi-ion electron-impact broadening. Extreme structural 
compression forces a massive coordination peak of $S_{ii}(q) \approx 3.76$. The 
outermost $3p$ bound state is well localized, with $95\%$ of its charge contained 
within the WS sphere radius.}
\label{Fig:H-Ti-spec-comp}
\end{figure}

Under the same framework, the nominal He-like plasma resolves into $\sim 33\%$ 
H-like, $17\%$ He-like, and $7\%$ Li-like active components; its reconstructed 
composite emission spectrum is shown in Fig.~\ref{Fig:He-Ti-spec-comp}.
Lastly, the high-ionization H-like titanium plasma contains $\sim 23\%$ H-like, 
$3\%$ He-like, and $0.1\%$ Li-like spectroscopic features. For this highly 
stripped regime, we omit the negligible Li-like contribution entirely and present 
the final line-emission spectrum in Fig.~\ref{Fig:H-Ti-spec-comp}.
These first-principles spectra, calculated from the NPA-DFT results, show that 
the real spectrum is not a single line centered at a thermodynamic average-atom
 transition energy obtained from the ``raw'' DFT eigenvalues.
The plasma itself is not a single-component 
fluid with an ``average ionization'' $Z^*$ except in a thermodynamic sense. It can 
be analyzed into different states of ionization~\cite{eos95} even within a
 thermodynamic theory. 
The real optical spectrum is a rich, broadened envelope composed of distinct satellite lines and 
core features that are physically split and broadened by the \textit{instantaneous integer states} 
of the spectator valence charges. 

If we start form the thermodynamic DFT-based $Z^*$
which is 19.11 for our Li-like Ti-plasma, we find from  Eq.~\ref{eq:w_ion_def} that it contains 
$\sim 10\%$ H-like, $32\%$ He-like, and $28\%$ Li-like spectroscopic emitters. Then we can
define an average spectroscopic ionization $Z^*_{\rm opt}=20.42$. However, unlike $Z^*$, this
$Z^*_{\rm opt}$ does not appear anywhere in the theory.

\section{Summary}
\label{sec:summary}
We have presented a theory combining self-interaction-corrected Slater transition states,
 cutoff-free quantum partial-wave $T$-matrix broadening, coherent multi-ion scattering effects
arising from the ion-ion structure factor, and disordered multi-center tight-binding
 cage theory directly within the NPA framework. Thereby we obtain a computationally
 convenient, parameter-free description of X-ray line shifts 
and widths from bound-sates in ions while including energy-level-delocalization effects at the
 Mott pressure-ionization threshold. Our low-$\ell$ cross-channel
 coupling approach within the physical 
quadrupole boundary ($|\ell_1-\ell_2| \le 2$) demonstrates that long-range 
structural correlations contained in $S_{ii}(k)$ induce a powerful $20\%$ to
 $33\%$ physical line-narrowing effect across all compressed regimes studied here,
by quenching forward small-angle phase interruptions.

Moreover, the $\langle r_{nl}\rangle$-calibrated hydrogenic benchmark offers a fast, 
accurate analytical cross-check for dense-plasma spectroscopic diagnostics. 
Nominal Li-like, He-like, or H-like designations based on the thermodynamic 
ionization balance obtained from DFT  consistently and transparently
 yield the weights of spectroscopically active channels within the DFTS 
approach to the spectra of dense, strongly coupled plasmas presented here.

Finally, setting $S_{ii}(k) = 1$ in the present formulation isolates the
uncorrelated single-site electron-impact limit, but does not by itself recover
the full weakly coupled ($\Gamma_{ii} < 1$) plasma line shape. Although
center-of-mass motion of the emitter and its surrounding cage produces a
free-streaming Doppler width that could be added directly in quadrature to
$\Gamma_{\mathrm{TB}}$, at $T_i = 20~\mathrm{eV}$ the Titanium $3p \to 1s$
Doppler FWHM ($\Gamma_D \approx 0.029~\mathrm{Ry} \approx 0.40~\mathrm{eV}$) is
negligible compared with the $\sim 8$--$11~\mathrm{Ry}$ collisional width. In
contrast, as weak coupling replaces collective cage oscillations with
independent single-ion trajectories, $\ell = 1$ dipolar Stark microfields with
non-Gaussian Holtsmark wings re-emerge; for simplicity, we do not attempt to
bridge that crossover (e.g., via correlated microfield models~\cite{Boercker1987})
as an asymptotic limit of the strongly coupled framework developed here. The existing
approaches for such weakly coupled plasmas are available in well known
plasma line-broadening codes, and hence need not be duplicated within the
present scheme.

\begin{acknowledgments}
The author thanks Professor Jim Dufty of the University of Florida for agreeing 
to read the manuscript. Our interest in constructing a computationally
convenient theory of line shapes and line shifts for highly compressed warm-dense
 plasmas was provoked by topical experiments reported by Frances Kraus et al.~\cite{Kraus26}.
\end{acknowledgments}

\newpage
\;\;
\appendix

\section{NPA Kohn-Sham (thermodynamic) energy levels for He-like and H-like
 titanium plasmas.}
\label{sec:appendix}

In the main text, Table~\ref{tab:Li-levels} presented the comprehensive 
bound-state energy-level structure of the Mott-onset Li-like titanium plasma. 
The corresponding bound eigenstates for the He-like and 
H-like titanium plasmas are compiled in Table~\ref{tab:He-levels} and 
Table~\ref{tab:H-levels}, respectively.

\begin{table}[htbp]
\caption{The ``raw'' NPA energy levels (in $\mathrm{Ry}$) and details of the 
bound eigenstates of He-like Ti ions in a compressed plasma with $Z^* = 20.01$, 
$T_e = 1.65$~keV, $\mu_e = -416.28~\mathrm{Ry}$, mass density $\rho = 
51.8~\mathrm{g/cm^3}$, ion sphere radius $r_{\mathrm{ws}} = 1.356~a_0$, and 
free electron density $n_e = 0.13 \times 10^{25}~\mathrm{e/cm^3}$.}
\label{tab:He-levels}
\begin{ruledtabular}
\begin{tabular}{lcccc}
States & Energy & Occup. & Radius & Charge in \\
$(n,l)$ & $-\varepsilon_{nl}$ & $f_{nl}$ & $\langle r_{nl}\rangle$~a.u. & 
WS-Sphere \\
\hline
$1s$ $(1,0)$ & 422.15 & 0.5121 & 0.0677 & 1.000 \\
$2s$ $(2,0)$ & 62.965 & 0.0515 & 0.2892 & 1.000 \\
$2p$ $(2,1)$ & 60.376 & 0.0505 & 0.2387 & 1.000 \\
$3s$ $(3,0)$ & 5.2557 & 0.0325 & 0.7317 & 0.967 \\
$3p$ $(3,1)$ & 4.0394 & 0.0323 & 0.6931 & 0.978 \\
$3d$ $(3,2)$ & 2.0859 & 0.0318 & 0.5857 & 0.984 \\
\end{tabular}
\end{ruledtabular}
\end{table}

\begin{table}[htbp]
\caption{The ``raw'' NPA energy levels (in $\mathrm{Ry}$) and details of the 
bound eigenstates of H-like Ti ions in a highly stripped plasma with 
$Z^* = 21.00$, $T_e = 2.50$~keV, $\mu_e = -698.38~\mathrm{Ry}$, mass density 
$\rho = 63.0~\mathrm{g/cm^3}$, ion sphere radius $r_{\mathrm{ws}} = 1.267~a_0$, 
and free electron density $n_e = 0.166 \times 10^{25}~\mathrm{e/cm^3}$.}
\label{tab:H-levels}
\begin{ruledtabular}
\begin{tabular}{lcccc}
States & Energy & Occup. & Radius & Charge in \\
$(n,l)$ & $-\varepsilon_{nl}$ & $f_{nl}$ & $\langle r_{nl}\rangle$~a.u. & 
WS-Sphere \\
\hline
$1s$ $(1,0)$ & 425.81 & 0.1849 & 0.0679 & 1.000 \\
$2s$ $(2,0)$ & 64.274 & 0.0307 & 0.2782 & 1.000 \\
$2p$ $(2,1)$ & 62.891 & 0.0305 & 0.2333 & 1.000 \\
$3s$ $(3,0)$ & 4.4286 & 0.0224 & 0.7350 & 0.944 \\
$3p$ $(3,1)$ & 3.3898 & 0.0223 & 0.6886 & 0.954 \\
$3d$ $(3,2)$ & 1.4591 & 0.0220 & 0.5753 & 0.975 \\
\end{tabular}
\end{ruledtabular}
\end{table}

\subsection{Exchange-correlation functionals used in this study}
In this study we have used the finite-$T$ exchange-correlation functionals
constructed from the classical-map for finite-$T$ interacting electrons~\cite{prl1}
and its parametrization by Perrot et al~\cite{PDW2000}. 
The electron-density parameter $r_s$ relevant to the three plasmas
studied here are in the range 0.45 a.u. to 0.5 a.u., while higher densities are
encountered inside the atomic core.  It is easily checked that
the numerical values of the finite-$T$ xc-functional in this regime of densities
predicted via the classical-map scheme are in good numerical agreement with 
those based on parametrizations of Monte-Carlo and Feynman-path simulation
data~\cite{Karasiev17,GDS17}.

\end{document}